\PassOptionsToPackage{expansion=false,protrusion=false}{microtype}
\documentclass[sigconf]{acmart}

\AtBeginDocument{%
  }

\graphicspath{{thesis/figures/}}

\setcopyright{none}
\renewcommand\footnotetextcopyrightpermission[1]{}

\usepackage{tabularx}
\usepackage{xspace}
\usepackage{pifont}
\newcommand{\layernum}[1]{\ding{\numexpr181+#1\relax}}

\newcommand{\pslong}{PowerSensor3\xspace}
\newcommand{\ps}{PS3\xspace}

\begin{document}

\title{Software-Defined Temporal Super-Resolution of GPU Power Sensing for LLM Inference}

\author{Anastasios Sidiropoulos}
\affiliation{%
  \department{Informatics Institute}
  \institution{University of Amsterdam}
  \city{Amsterdam}
  \country{The Netherlands}}
\email{tasos.sidiropoulos@student.uva.nl}

\author{Gon\c{c}alo Ferreira}
\affiliation{%
  \department{Informatics Institute}
  \institution{University of Amsterdam}
  \city{Amsterdam}
  \country{The Netherlands}}
\email{g.j.teixeiradepinhoferreira@uva.nl}

\author{Sangeeth Kochanthara}
\affiliation{%
  \institution{ASTRON, Netherlands Institute for Radio Astronomy}
  \city{Dwingeloo}
  \country{The Netherlands}}
\email{kochanthara@astron.nl}

\author{Bram Veenboer}
\affiliation{%
  \institution{ASTRON, Netherlands Institute for Radio Astronomy}
  \city{Dwingeloo}
  \country{The Netherlands}}
\email{veenboer@astron.nl}

\author{Shashikant Ilager}
\affiliation{%
  \department{Informatics Institute}
  \institution{University of Amsterdam}
  \city{Amsterdam}
  \country{The Netherlands}}
\email{s.s.ilager@uva.nl}

\renewcommand{\shortauthors}{Sidiropoulos et al.}

\begin{abstract}
GPUs dominate AI computation, and LLM workloads have become a major source of data centre load. Their power draw fluctuates at millisecond scale both during training and inference. In training, thousands of GPUs synchronously switch between computation and communication, while in inference, requests are batched and alternate between compute-bound prefill and memory-bound decode. At cluster scale, these swings stress power delivery and constrain provisioning. Managing this energy, from per-request attribution to power capping, requires high-frequency power visibility. Yet NVML, the on-board NVIDIA GPU sensor interface, reports windowed averages at intervals of up to one second, missing these dynamics. External instruments measure power rails directly at kilohertz rates, but require per-node installation and are impractical at scale in multi-tenant environments.
We present a software-based temporal super-resolution approach that reconstructs high-frequency (up to 20\,Hz) GPU power traces at runtime from NVML telemetry and vLLM request logs. A lightweight multilayer perceptron, trained offline against hardware measurements from an external sensor, fuses 1\,Hz NVML readings with request-level metadata from the vLLM serving engine. On bursty workloads served by vLLM, it reduces power estimation error by 71\% (MAE of 4.05\,W vs.\ 13.79\,W for raw NVML) and per-request energy attribution error by 89\% (from 14.3\% to 1.55\%).
We further evaluate the utility of super-resolution in a closed-loop use case: a DVFS-based GPU power-capping controller. In replay, the estimates detect 64\% of cap violations versus 42\% for raw NVML.
Our results show that software-based super-resolution supports per-request energy attribution in vLLM serving and helps power management tools to accurately diagnose and take decisions.

\end{abstract}


\maketitle
\pagestyle{plain}
\setlength{\emergencystretch}{3em}

\section{Introduction}
\label{sec:intro}

Energy efficiency has emerged as a primary concern in Artificial Intelligence (AI) systems as both model scale and query volumes continue to grow. Data centres already account for a substantial and rapidly increasing share of global electricity consumption~\cite{IEA2023_datacenter}, with GPUs representing the dominant power consumers for AI and High-Performance Computing (HPC) workloads~\cite{choukse2025powerstabilization}. Recent empirical work on Large Language Model (LLM) inference demonstrates that per-query energy varies considerably between models, serving configurations, and deployment environments, and that inference is expected to dominate the lifetime energy footprint of deployed models~\cite{samsi2023hpec,fernandez2025acl,wilkins2024hotcarbon,patel2024asplos,wilhelm2025_euromlsys}.

GPU power consumption is highly dynamic across both training and inference workloads. During large-scale training, the synchronous alternation between compute and communication phases cau\-ses each GPU's power draw to cycle between near-Thermal Design Power (TDP) and near-idle in a regular, predictable pattern~\cite{choukse2025powerstabilization}.
Individually, this is not problematic, but when thousands of GPUs cycle in lockstep, the aggregate swings can reach tens of megawatts \cite{choukse2025powerstabilization}. Inference workloads are dynamic in a different way: request arrivals are irregular, batch sizes change continuously, and the computational cost of each token varies with sequence length and mo\-del architecture, producing bursty power behaviour at the level of individual GPUs~\cite{patel2024asplos,stojkovic2025dynamo}. In both cases, power consumption fluctuates on timescales well below one second.
These fluctuations happen faster than on-board sensors can observe. For instance, on an A100, the compute-bound prefill of a long prompt can drive the GPU close to its power limit for a few hundred milliseconds before power drops in the memory-bound decode phase, yet NVIDIA's on-board power interface, NVML~\cite{nvidia_nvml_doc}, reports a one-second moving average that lowers this peak and hides how long it lasted. Using such averaged traces introduces errors into the algorithms that rely on them. A cluster scheduler enforcing a power budget~\cite{patel2024asplos,wilkins2024hotcarbon} cannot tell whether a GPU briefly exceeded its share, and a serving engine that adapts batch size or clock frequency~\cite{wilhelm2025_euromlsys,fernandez2025acl} reacts to power that no longer exists. Likewise, power-limit tuning~\cite{you2023zeus}, energy-budgeted scheduling~\cite{gu2023_energysched}, and adaptive inference partitioning~\cite{may2024dynasplit} all require accurate power readings at sub-second resolution, which current sensors do not provide.

\subsection{Problem statement}
Current GPU power sensing presents a fundamental trade-off. On-board software sensors such as NVML are available on every GPU but lack the temporal resolution needed for sub-second power management. External hardware sensors~\cite{vanderVlugt2025powersensor3,arafa2020verified,burtscher2014gpu_power} provide high-fre\-quency ground truth, but they are difficult to scale because they must be installed on individual nodes.
Therefore, to address this challenge, we investigate the following three research questions:

\begin{description}
  \item[RQ1] What temporal resolution can software-defined GPU\\power estimation achieve, and how accurate is it compared to hardware sensing?
  \item[RQ2] Does temporal super-resolution improve per-request energy attribution for vLLM serving?
  \item[RQ3] How does higher-resolution hardware sensing affect\\DVFS-based GPU power capping, and what changes when soft\-ware-defined estimates are needed as feedback?
\end{description}

\subsection{Contributions}

We develop a \emph{software-defined} approach to GPU power tracing for LLM serving using temporal super-resolution. Our solution relies on hardware sensing only during training.
We formulate software-defined power estimation as \emph{temporal super-resolution}. We instrument a single serving node with an external power meter \pslong{} (\ps{})~\cite{vanderVlugt2025powersensor3} to record high-frequency power measurements and use them as ground-truth labels to train a power model.

For each one-second window, the model takes a single NVML reading together with request-level metadata from the LLM serving engine (vLLM) and reconstructs the power trace within that window at up to 20\,Hz. \ps{} measurements serve as training labels and are not needed at runtime. Because the model maps a fixed-length feature vector to a fixed-length trace, each window can be treated as an independent regression problem.
We explore estimators of increasing expressiveness, from analytical duty-cycle reconstructions and linear regression to Gradient-Boosted Trees (GBT) and a Multi-Layer Perceptron (MLP) (Section~\ref{sec:design:model_selection}).
 GBT and the MLP achieve equivalent accuracy;  we deploy the MLP because of its sub-millisecond inference latency and simple runtime integration.
We evaluate the approach on bursty LLM inference workloads derived from BurstGPT traces~\cite{wang2024burstgpt} and served with vLLM. We further assess its practical impact by using it as the power feedback of a power-capping controller based on dynamic voltage and frequency scaling (DVFS), following BatchDVFS~\cite{nabavinejad2022batchdvfs}. We evaluate it on the instrumented node and leave transfer to other nodes and GPU architectures for future validation. Our key contributions are as follows.

\begin{itemize}
    \item A software-defined framework for sub-second (up to 20\,Hz)
    temporal super-resolution of GPU power consumption, together with a
    systematic comparison of analytical, linear, and nonlinear
    estimators.
    \item An evaluation of super-resolution accuracy for per-request energy attribution.
    \item An end-to-end assessment of fine-grained sub-second power traces as the feedback signal of a DVFS-based power-capping controller under vLLM serving.
\end{itemize}

We provide our code and the collected high-frequency GPU pow\-er dataset publicly at \url{https://github.com/Large-scale-Sustainable-Computing-LSC/gpu-power-superres}.

\section{Background and Motivation}
\label{sec:background}
This section provides the background details including
the power behaviour of LLM workloads, the limitations of existing GPU power telemetry, and the \pslong{} (\ps{}) platform we use for ground-truth measurement.

\subsection{Power characteristics of LLM workloads}
\label{sec:background:llm}

LLM workloads differ from traditional HPC workloads in that their GPU power fluctuates at sub-second, often millisecond, timescales. In training, synchronous data- and model-parallel execution alternates between compute and communication phases, causing GPU power to rise and drop sharply across thousands of GPUs at the same time. LLM serving, which is the focus of this paper, shows similar fine-grained variability driven by several factors. It is dominated by autoregressive decoding, where each request generates output token by token and invokes many short GPU kernels. This produces frequent alternations between low utilisation and short, high-intensity spikes.

This variability is further amplified by the production traffic patterns and the design of modern LLM serving systems. Production traffic is bursty, with request arrival rates varying by orders of magnitude over time and sequence lengths varying widely~\cite{wang2024burstgpt}. Serving systems such as vLLM~\cite{kwon2023vllm} handle this traffic with continuous batching and paged KV cache management to maximise GPU throughput, adding and removing requests from the running batch at every iteration. Prefill (processing a new prompt) is compute-intensive and draws high power, whereas decode (generating tokens one at a time) is memory-bound and draws substantially less power~\cite{patel2024asplos,patel2024splitwise,stojkovic2025dynamo}. As the mix of prefill and decode work changes from one iteration to the next, GPU power can move between near-idle and peak draw within fractions of a second. As a result, coarse-grained power measurement (such as NVML) can miss these short spikes; so LLM serving requires measurement at sub-second granularity to capture these sub-second dynamics.

\subsection{Need for fine-grained GPU power measurement}

\label{sec:background:granular}

\begin{figure}[t]
  \centering
  \includegraphics[width=\columnwidth]{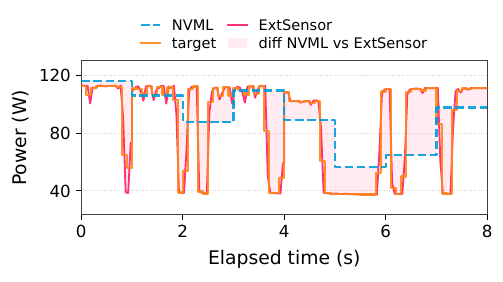}
  \caption{NVML readings at 1,s granularity miss rapid power changes, deviating from \ps{} by up to 77.8\,W in the illustrated excerpt. A \ps{}-derived 100\,ms-bin target reduces the mean absolute discrepancy from 23.3\,W to 3.4\,W (85.5\%), illustrating the benefit of finer temporal resolution.}
  \label{fig:nvml-ps3-intro}
\end{figure}

Modern GPU power management techniques rely on timely and accurate power readings. For instance, cluster schedulers use them to enforce power caps and energy budgets~\cite{patel2024asplos,wilkins2024hotcarbon}. Similarly, LLM serving engines use them to decide when to adjust batch sizes or clock frequencies~\cite{wilhelm2025_euromlsys,fernandez2025acl}, and DVFS controllers use them as feedback to keep power within safe limits~\cite{nabavinejad2022batchdvfs,kakolyris2025throttllem}. To react to the rapid power fluctuations described above, these techniques need power readings at sub-second granularity.

NVIDIA GPUs, the \textit{de facto} hardware standard for LLM workloads, offer built-in power telemetry through NVML~\cite{nvidia_nvml_doc}, which reports windowed averages at irregular intervals ranging from tens of milliseconds to roughly one second, depending on the GPU generation~\cite{yang2024accurate,choukse2025powerstabilization}. These readings suffice for coarse energy accounting, but can miss short spikes or smooth out sub-second transients during LLM serving, leading to workload-dependent over or underestimation of energy~\cite{yang2024accurate,wagner2025influence}. As shown in Figure~\ref{fig:nvml-ps3-intro}, GPU power during LLM serving repeatedly drops from around 110 W to 40 W and recovers within a second. NVML reports only one value per second and misses most of these changes (the ``diff'' area), deviating from \ps{} by up to 77.8 W. A $100\text{ms}$ resolution reduces this discrepancy by 85.5\%, which shows how much information is lost at one-second granularity.

Finer-grained profiling tools such as CUDA Profiling Tools Interface (CUPTI)~\cite{nvidia_cupti_doc} expose sub-millisecond kernel timing and ker\-nel-level metrics, but they do not report power directly, and collecting these metrics adds profiling overhead that makes continuous use in production serving impractical. Nevertheless, we consider CUPTI metrics as candidate features in Section~\ref{sec:design} and evaluate their cost and benefit in Section~\ref{sec:rq1}.

External hardware sensors such as oscilloscopes, current clamps, and dedicated measurement boards provide ground-truth readings, and can sample power at rates up to tens of kilohertz, capturing transient behaviour missed by NVML entirely~\cite{vanderVlugt2025powersensor3,arafa2020verified,burtscher2014gpu_power}.
However, they require physical installation on each node, are unavailable in cloud and multi-tenant environments, and are impractical to maintain across large clusters.

\subsection{\pslong{}}
\ps{}~\cite{vanderVlugt2025powersensor3} is the external instrument used throughout this paper as ground truth. It is an open-source hardware and software toolkit, released under the CERN Open Hardware License, that samples voltage and current at up to 20\,kHz across the power rails feeding a PCIe device. Its reported worst-case accuracy is $\pm$4.2\,W peak-to-peak with long-term drift of only $\pm$0.09\,W over 50 hours, and it resolves power transients at individual GPU kernel boundaries. A complete three-rail \ps{} setup costs under \texteuro\,100 in components, but installation is invasive, as it requires removing a resistor and soldering into the board's power delivery path. For this reason we use it only as a one-time source of training labels and a validation baseline (Section~\ref{sec:design}), not as a permanent deployment requirement.

\section{Related Work}

Prior work on GPU power measurement either relies on hardware-only
instrumentation, which is accurate but hard to scale, or on
software-only methods that scale easily but offer only coarse temporal
granularity. In this section, we review state of the art in power measurement,   and discuss power management techniques relevant to LLM workloads.

\label{sec:related}

\textbf{On-board GPU power telemetry}
NVML~\cite{nvidia_nvml_doc} is the standard interface for reading built-in power telemetry on NVIDIA GPUs. Its readings are averaged over windows of up to one second. Previous studies ~\cite{yang2024accurate} have evaluated  over 70 GPUs across 12 generations and show that NVML reports windowed averages at irregular
intervals, leading to large per-kernel energy errors for short workloads. Similarly, Wagner and Vashisth~\cite{wagner2025influence} confirm these findings on ML workloads using oscilloscope measurements, reporting 3--8\% average and up to 19\% maximum energy error; they also find the error is bidirectional, with NVML underestimating for short kernels and
overestimating for longer ones depending on the workload's temporal
structure. At data centre scale, Choukse et al.~\cite{choukse2025powerstabilization} report that even the reliable 100 ms in-band GPU power counters are too slow to detect power swings at 20 Hz during synchronised training. Few works ~\cite{yang2024accurate}
 propose sampling mitigations that reduce NVML measurement errors, however,  these  strategies does not address underlying temporal limitations. Our
work takes a different approach. Instead of improving how NVML is queried, we treat its coarse readings as input features and use a learned model to reconstruct higher-frequency power traces.
\\
\textbf{External power measurement.}
External instruments such as oscilloscopes~\cite{arafa2020verified} and Powersensor3~\cite{vanderVlugt2025powersensor3} avoid NVML's limitations by measuring voltage and current directly on GPU power rails at up to 20\,kHz. However, these devices require physical installation on each node and are impractical at cluster scale. Rather than treating external sensing as a permanent deployment requirement, we use \ps{} as a one-time source of ground-truth training labels and as a validation baseline, allowing the model to be deployed using only software-accessible signals.
\\
\textbf{Software-defined power models.}
Prior software-defined power estimation approaches  depend on either simulation-based or data-driven approaches.
GPUWattch~\cite{leng2013gpu_power} and AccelWattch~\cite{kandiah2021accelwattch}
model power from micro-architectural simulation, but require access to GPU internals unavailable at runtime. Data-driven models use regression~\cite{adhinarayanan2016online}, Random
Forests~\cite{braun2021simplemodel}, or polynomial
fitting~\cite{cai2017neuralpower} to predict power from performance
counters or kernel features. Most calibrate against NVML, inheriting its limitations. Dash et al.~\cite{dash2024automated} is most relavant work to us, which uses an external  monitor (Monsoon) on mobile GPUs, but they do not target temporal super-resolution or evaluate downstream impact. Our
model differs in two ways. First, we calibrate against \ps{} ground truth rather than NVML. Second,  we perform temporal super-resolution, producing 20\,Hz estimates from 1\,Hz NVML input augmented with serving-engine
metadata.
\\
\textbf{GPU power management.}
Power management techniques use power readings at runtime to make control decisions, so their outcomes depend directly on the quality of these readings.  BatchDVFS~\cite{nabavinejad2022batchdvfs} coordinates batch size and GPU clock frequency under a power cap for DNN inference workloads. The authors note that NVML ``sometimes leads to missing the power consumption spikes’’ and suggest that finer-grained measurements would improve control. In this work, we directly test this hypothesis.
Similarly, DynamoLLM~\cite{stojkovic2025dynamo} optimises GPU count, parallelism, and frequency using nvidia-smi profiling, throttLL’eM~\cite{kakolyris2025throttllem} predicts KV cache usage to proactively throttle GPU frequency, and Wilkins et al.~\cite{wilkins2024hotcarbon} build offline energy models for heterogeneous LLM serving. All of these rely on NVML for power feedback without evaluating how its limitations affect their outcomes. Spaan et al.~\cite{spaan2026kerneldvfs} apply kernel-level DVFS for LLM training and acknowledge NVML’s coarse resolution, citing \ps{} as a more accurate alternative, but do not evaluate it. Their work also targets training and kernel-level scaling, whereas ours targets inference and batch-level control. GridPilot \cite{constantinescu2026gridpilot} polls NVML at 100 Hz for grid-responsive power management, but does not check how many distinct values NVML returns per second. In our measurements (Section~\ref{sec:design}), NVML returned only one distinct reading per second on the RTX~A4000, so polling at 100 Hz on this hardware would still give an effective sensing rate of 1 Hz. All these systems depend on coarse-grained NVML for power reading. However, we develop a accurate, high resolution power model and evaluate whether super resolution of power signal improves control outcomes.

Overall, Table~\ref{tab:related_summary} summarises how prior work compares with ours. Measurement studies capture sub-second power but do not use it for power management, while most modelling and control work relies on coarse NVML readings. Our work combines sub-second power estimation with downstream power control, using \ps{} as ground truth.

\begin{table}[t]
\centering
\caption{Summary of related work. M = Measurement, P = Power modelling, C = Power management/control.}
\label{tab:related_summary}
\footnotesize
\setlength{\tabcolsep}{0pt}
\begin{tabular*}{\columnwidth}{@{\extracolsep{\fill}}lcccc}
\toprule
\textbf{Work} & \textbf{Cat.} & \textbf{Ground truth} &
\shortstack[c]{\textbf{Sub-}\\\textbf{sec.}} &
\shortstack[c]{\textbf{Down-}\\\textbf{stream}} \\
\midrule
Yang et al.~\cite{yang2024accurate}                 & M   & Oscilloscope & \checkmark & --         \\
Wagner \& Vashisth~\cite{wagner2025influence}       & M   & Oscilloscope & \checkmark & --         \\
Choukse et al.~\cite{choukse2025powerstabilization} & M,C & GPU counters & \checkmark & \checkmark \\
\ps{}     & M   & Hall-effect  & \checkmark & --         \\
GPUWattch~\cite{leng2013gpu_power}                  & P   & WattsUp      & --         & --         \\
AccelWattch~\cite{kandiah2021accelwattch}           & P   & NVML         & --         & --         \\
Adhinarayanan et al.~\cite{adhinarayanan2016online} & P   & NVML         & --         & --         \\
Braun et al.~\cite{braun2021simplemodel}            & P   & NVML         & --         & --         \\
NeuralPower~\cite{cai2017neuralpower}               & P   & NVML         & --         & --         \\
Dash et al.~\cite{dash2024automated}                & P   & Monsoon      & --         & --         \\
BatchDVFS~\cite{nabavinejad2022batchdvfs}           & C   & NVML         & --         & \checkmark \\
DynamoLLM~\cite{stojkovic2025dynamo}                & C   & NVML         & --         & \checkmark \\
Spaan et al.~\cite{spaan2026kerneldvfs}             & C   & NVML         & --         & \checkmark \\
Wilkins et al.~\cite{wilkins2024hotcarbon}          & C   & NVML         & --         & --         \\
GridPilot~\cite{constantinescu2026gridpilot}        & C   & NVML         & \checkmark & \checkmark \\
throttLL'eM~\cite{kakolyris2025throttllem}          & C   & NVML   & --         & \checkmark \\
\midrule
\textbf{This work}                                  & P,C & \ps{}          & \checkmark & \checkmark \\
\bottomrule
\end{tabular*}

\end{table}

\section{ Design and Methodology}
\label{sec:design}
In this section, we describe the design of our framework for fine-grained GPU power estimation. We first formulate the problem, then present the system architecture, the feature sources, the power reconstruction model, and the training pipeline.

\subsection{Problem formulation}
\label{sec:design:formulation}

We formulate GPU power super-resolution as a supervised reconstruction task. Given coarse telemetry and workload information for a monitoring window, the goal is to estimate how GPU power varies within that window. Each window $W_t = [t{-}\Delta, t)$ of length $\Delta$ is described by a feature vector $\mathbf{x}_t \in \mathbb{R}^{d}$, built from on-board GPU telemetry and serving-engine request logs (Section~\ref{sec:design:features}). It is paired with a target $\mathbf{y}_t \in \mathbb{R}^{K}$, the reference power trace for $W_t$ averaged into $K$ equal sub-intervals. The learning task is to find a function $f_\theta : \mathbb{R}^{d} \to \mathbb{R}^{K}$ that minimises the deviation between $f_\theta(\mathbf{x}_t)$ and $\mathbf{y}_t$. Each window is predicted independently, and every feature in $\mathbf{x}_t$ uses only information available by time $t$, so the model is causal and can run online without lookahead. In our implementation, $\Delta = 1$~s, $d = 27$ (18 NVML and 9 request-level features), and $K = 20$, giving a 50~ms output resolution.

\subsection{System model}
\label{sec:design:arch}
\begin{figure}[t]
  \centering
  \includegraphics[width=\columnwidth]{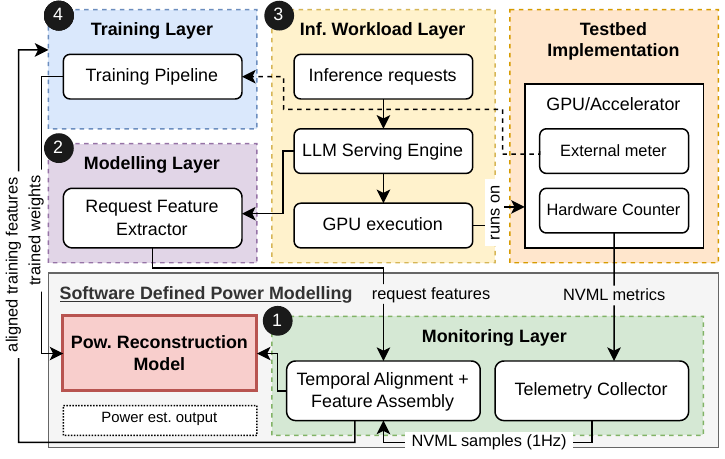}
  \caption{System architecture for GPU power super-resolution. The modelling layer extracts nine request-level features from vLLM logs, and the monitoring layer aligns them with 18 NVML metrics sampled at 1\,Hz. For each one-second window, the MLP maps the resulting 27-dimensional feature vector to 20 power estimates, one per 50\,ms interval. \ps{} measurements from the GPU/Accelerator provide the training targets.}
  \label{fig:system_model_annotated}
\end{figure}

Figure~\ref{fig:system_model_annotated} shows the high level view of our system model. The monitoring layer (\layernum{1}) collects GPU telemetry and aligns it with the request-level features extracted by the modelling layer (\layernum{2}). The inference workload layer (\layernum{3}) serves LLM requests on the GPU, and the training layer (\layernum{4}) fits the predictive model using \ps{} measurements as targets. The trained model takes the assembled features as input and reconstructs the GPU power trace.

\paragraph{\layernum{1} Monitoring Layer.}
Data collection occurs simultaneously from NVML at 1\,Hz and \ps{} at 20\,kHz. NVML samples are collected through a dedicated monitoring thread that polls GPU metrics at approximately 1-second intervals throughout each experimental run~\cite{nvidia_nvml_doc}. In parallel, \ps{} continuously samples voltage and current on the three GPU power rails.\par
Because NVML and \ps{} operate with independent clocks and no shared synchronisation signal, temporal alignment is required to match NVML samples with corresponding \ps{} measurements. At the moment the \ps{} recording process starts, the launcher script writes the current Coordinated Universal Time (UTC) epoch timestamp to a file. Since \ps{} measurements carry relative timestamps (seconds since recording start), the absolute time of any \ps{} sample is computed as:
\[
  t_{\text{abs}} = t_{\text{relative}} + t_{\text{psrun\_start\_epoch}}
\]

NVML samples are already timestamped in UTC. A timezone correction is auto-detected from the host system clock to account for any discrepancy between wall-clock representations. This deterministic alignment avoids iterative search and provides sub-se\-cond accuracy, after which each 1-second NVML window $[t{-}1, t)$ is paired with the corresponding high-frequency \ps{} samples for label construction.

Throughout this paper, a \textbf{window} refers to a contiguous 1-sec\-ond time interval $[t{-}1, t)$ anchored at an NVML sample timestamp $t$; it is the fundamental unit of prediction and evaluation.

\paragraph{\layernum{2} Modelling Layer.}
The Request Feature Extractor derives nine request-level features from vLLM logs for each one-second monitoring window. The monitoring layer aligns these features with NVML telemetry and assembles the input vector that the MLP uses to reconstruct the GPU power trace.

\paragraph{\layernum{3} Inference Workload Layer.}
The vLLM serving engine handles inference requests and executes them on the GPU. Its request logs feed the Request Feature Extractor, while GPU metrics reach the Telemetry Collector via NVML. In all experiments, a single LLM serving workload dominates GPU activity, so the power readings from NVML and \ps{} primarily reflect that workload.

\paragraph{\layernum{4} Training Layer.}
The training pipeline pairs each one-second feature vector with \ps{} measurements from the same window, aggregated into twenty 50\,ms intervals. These paired inputs and targets are used to fit the MLP offline. At runtime, the trained MLP reconstructs the power trace from NVML telemetry and vLLM request features alone.

\subsection{Feature sources and selection}
\label{sec:design:features}
Each one-second window is represented by  features from two complementary sources. The Telemetry Collector samples  NVML metrics   that describe the GPU state, and the Request Feature Extractor derives  features from vLLM logs (see Table \ref{tab:request_features}, in Appendix \ref{app:feature_tables})  that describe request activity. The monitoring layer aligns both sources into a single input vector to be consumed by the power reconstruction model.
\par

Additionally, we evaluated CUPTI kernel-level metrics as a replacement for or a complement to the vLLM request features. Although CUPTI provides sub-millisecond kernel information, it adds around 600 features per window and requires profiling the serving engine at runtime. On the bursty workload subset, replacing the vLLM features with CUPTI increased test MAE from 2.93 to 5.73\,W, and adding CUPTI to the vLLM features still increased it to 3.89\,W (see Appendix \ref{tab:cupti_results}, or results Section \ref{app:extra} for results). With our dataset size, the large CUPTI feature set adds noise rather than useful signal. We therefore retain only the NVML and vLLM request features, which are cheaper to collect and give better accuracy.

\paragraph{NVML features.}
We first queried all metrics exposed by the NV\-ML API on the GPU using \texttt{pynvml}, obtaining 20 candidate features. Two cumulative counters (\texttt{total\_energy\_mj} and \texttt{pcie\_replay\_\allowbreak{}counter}) were removed because they do not represent instantaneous GPU state and would introduce a non-stationary trend into the input. The remaining 18 features (see  Table~\ref{tab:nvml_features}, in Appendix \ref{app:feature_tables}), capture the GPU's electrical, thermal, and computational state at each 1\,Hz sample.

\paragraph{Request-level features.}
For each window $[t{-}1, t)$, we compute 9 features from the vLLM request log that provide the model with workload context that NVML alone cannot observe ({see  Table~\ref{tab:request_features}, in appendix \ref{app:feature_tables}).  This is a form of cross-layer telemetry fusion, in which a software-level log compensates for what the hardware sensor cannot resolve at NVML's sampling rate. Among these, \texttt{ac\-tive\_\allowbreak{}fraction} (the fraction of the window during which at least one request was being processed), acts as a physical proxy for the GPU's compute duty cycle, directly constraining the sub-second shape of the reconstructed trace. All features respect zero-look\-ahead semantics; requests that have started but not yet completed by time $t$ are counted as active through $t$, matching the information available to a real-time deployment.

\subsection{Power reconstruction model}
Both input and output are fixed-length numeric vectors (27 features in, 20 power bins out), so the task is a standard tabular regression problem, with an additional requirement for low inference latency at deployment. We compared four model families (Figure~\ref{fig:model_selection}; full ladder in Table~\ref{tab:model_selection}, Appendix~\ref{app:extra}).

\subsubsection{Model selection}
\label{sec:design:model_selection}

A natural first attempt is a duty-cycle analytical model: given \texttt{active\_fraction} and \texttt{power\_draw\_w}, one can construct a two-level square wave without any learned model. Even with oracle placement of the active block, this achieves only 15.8\,W MAE, worse than simply repeating the NVML reading (ZOH, at 13.8\,W): committing to the wrong shape is worse than committing to no shape at all, because real GPU power traces exhibit ramps, variable decode levels, and thermal effects that a two-para\-meter model cannot capture. Ridge regression on all 27 features reaches 7.54\,W MAE, roughly halving the error compared to ZOH. The features clearly carry predictive signal, but closing the remaining gap requires nonlinear models. A three-layer MLP achieves $4.05\pm0.03$\,W MAE across 5 seeds, nearly halving the ridge regression error; a Gradient-Boosted Tree (GBT) ensemble trained on the same data obtains a statistically equivalent $4.02\pm0.02$\,W MAE, suggesting the features, not the architecture, are the limiting factor. The MLP has 29$\times$ lower inference latency than the GBT and requires only a single PyTorch module rather than 20 separate serialised tree models, so we select the MLP for deployment.

\begin{figure}[t]
  \centering
  \includegraphics[width=0.9\columnwidth]{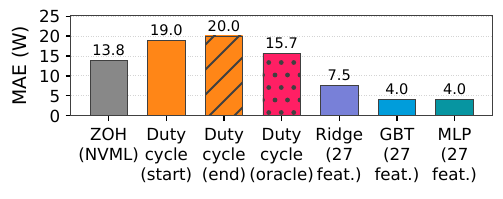}
  \caption{Model selection ladder. The duty-cycle square wave (even with
  oracle placement) is worse than the flat Zero-Order Hold (ZOH) baseline. Ridge regression
  captures linear structure but plateaus. GBT matches the MLP; the MLP is
  chosen for deployment simplicity.}
  \label{fig:model_selection}
\end{figure}

\begin{table}[H]
\centering
\caption{MLP architecture. The parameter count includes bias terms and
LayerNorm scale/shift parameters.}
\label{tab:mlp_architecture}
\footnotesize
\setlength{\tabcolsep}{0pt}
\begin{tabular*}{\columnwidth}{@{\extracolsep{\fill}}clcc}
\toprule
\textbf{Layer} & \textbf{Operation} & \textbf{Output dim.} & \textbf{Parameters} \\
\midrule
0 & Input                     & 27  & --        \\
1 & Linear + LayerNorm + GELU & 128 & 3{,}712   \\
2 & Linear + LayerNorm + GELU & 128 & 16{,}640  \\
3 & Linear + LayerNorm + GELU & 64  & 8{,}320   \\
4 & Linear (output)           & 20  & 1{,}300   \\
\midrule
  & \textbf{Total}            &     & \textbf{30{,}292} \\
\bottomrule
\end{tabular*}
\end{table}

\subsubsection{MLP architecture}
\label{sec:design:mlp}

The network has three hidden blocks (Linear~$\to$~LayerNorm~$\to$~GELU) and a final linear layer that outputs the 20 power bins (Table~\ref{tab:mlp_architecture}, Figure~\ref{fig:mlp_architecture}). Each window is predicted independently using only features from $[t{-}1, t)$, with no dependence on earlier predictions.\par
The output layer produces 20 bins per 1-second window, a 20\,Hz (50\,ms) temporal resolution. The output resolution was chosen ba\-sed on the temporal structure of the workload and not on the sensor's native rate. The latter does not have the needed granularity to capture LLM workload power trasitions (typically observed at 200--500\,ms, with prefill bursts as short as 100\,ms). At 20\,Hz (50\,ms bins), even the shortest transition gets at least two bins, enough to resolve its shape and timing. Section~\ref{sec:rq1} shows that going beyond 20\,Hz yields diminishing returns.

\begin{figure}[H]
\centering
\includegraphics[width=0.9\columnwidth]{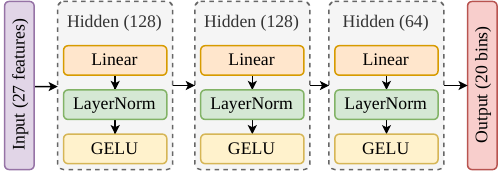}
\caption{MLP architecture dataflow. The 27-dimensional input passes
through three hidden blocks (Linear $\rightarrow$ LayerNorm
$\rightarrow$ GELU) before a final linear projection produces 20 output
bins.}
\label{fig:mlp_architecture}
\end{figure}

\subsection{Training pipeline}
\label{sec:design:training}

The training pipeline fits the power reconstruction model (MLP) offline using data recorded during LLM serving runs. It pairs each one-second feature vectored, assembled from NVML telemetry and vLLM request logs, with a 20 reference power values derived from \ps{} measurements over the same window. This supervision lets the MLP learn how power varies within the window, so at runtime it can reconstruct the trace from NVML telemetry and vLLM request features alone.\par

The training objective is a composite loss on z-score normalised targets, $\mathcal{L} = \text{L1}(\hat{y}, y) + 0.5 \cdot \text{MSE}(\hat{y}, y)$, where L1 encourages robust estimation and the MSE term penalises large deviations more heavily, improving accuracy on power spikes. Because high-power transients are underrepresented in the training set, we oversample windows whose mean \ps{} power exceeds 80\,W by a factor of 10$\times$ during training only; validation and test sets retain their natural distribution. We optimise using AdamW with an initial learning rate of $10^{-3}$ and weight decay of $10^{-4}$, combined with a cosine annealing schedule reducing the learning rate to $10^{-6}$ over 300 epochs. Gradient norms are clipped at 1.0. Early stopping with a patience of 50 epochs monitors validation MAE; convergence was typically observed between epochs 140 and 170 across seeds. The batch size is 256. All results are reported as mean $\pm$ standard deviation across 5 random seeds.

\section{Implementation and Experimental Setup}
\label{sec:setup}

\subsection{Implementation}
We implement the power reconstruction pipeline in Python. A background thread polls NVML at 1\,Hz via \texttt{pynvml}, and the pipeline combines each sample with request features extracted from vLLM serving logs. A Pytorch MLP maps each 1-second window to 20 power estimates, using aligned \ps{} measurements as targets during offline training. All code and data are publicly available\footnote{\url{https://github.com/Large-scale-Sustainable-Computing-LSC/gpu-power-superres}}.

\subsection{Workload and s infrastructure}
\label{sec:setup:workload}
For the \emph{inference model}, we use \textbf{Qwen2.5-7B-Instruct}, a 7-billion-parameter instruction-tuned language model. In half-precision the model requires approximately 14\,GB of device memory for weights, with additional overhead for activations and KV cache. The model is served using vLLM, an open-source, high-throughput serving engine designed for LLM workloads~\cite{kwon2023vllm}, which gives us realistic scheduling, batching, and KV cache behaviour that approximates production LLM serving systems.\par
For \emph{prompt generation}, to achieve realistic prompt lengths we use BurstGPT~\cite{wang2024burstgpt}, a real-world LLM workload dataset constructed from Azure OpenAI GPT services that provides token-length distributions across millions of requests. We use its token-length distributions to create synthetic prompts submitted to Qwen2.5-7B-Instruct via the vLLM API.\par
The request \emph{arrival rate} process is designed separately to emulate the bursty arrival behaviour observed in real-world serving traces~\cite{wang2024burstgpt,patel2024asplos}, producing power traces with frequent idle-to-active transitions. It is composed of five stochastic patterns, mixed in the following proportions: rapid bursts (25\%, multiple requests arriving within milliseconds), single short requests (25\%), single long requests (15\%), batch arrivals (20\%, exercising vLLM's continuous batching), and pauses (15\%, idle intervals of several seconds). This mixture creates power swings from 15\,W in idle to 120\,W in active inference.

\subsection{Setup}
 In our \emph{testbed} we specifically use NVML and \ps{}, and instantiate two architecture roles. Coarse GPU telemetry as model input and fine-grained reference measurements as training targets (see Figure~\ref{fig:mlp_architecture} in Section~\ref{sec:design}). We use \ps{} for training and evaluation, while runtime reconstruction uses only NVML telemetry and vLLM request features.
All experiments run on a single node of a national research cluster, fitted with an NVIDIA RTX~A4000 GPU (16\,GB GDDR6, 6{,}144 CUDA cores). The GPU has a default power limit of 140\,W, configured to a 130\,W cap on this node. The GPU's power delivery path is instrumented with \ps{}, which samples voltage and current at up to 20\,kHz across three power rails (3.3\,V PCIe, 12\,V PCIe, and 12\,V auxiliary) and exposes calibrated power measurements to the host.\par
The primary \textit{baseline} is Zero-Order Hold (ZOH): for each 1-second window, the single NVML power reading is repeated across all 20 output bins. ZOH serves as a reference for using the measured NVML power without reconstructing within-window variation. Comparison with published estimation methods remains open (see future work in Section~\ref{sec:discussion}).\par

The \emph{dataset} is split temporally, not randomly, to respect the sequential nature of the data and avoid leakage of autocorrelated signals. The training, validation, and test sets comprise the first 4{,}878 windows, the next 1{,}045 windows, and the final 1{,}047 windows, respectively. Two additional out-of-distribution (OOD) sets assess generalisation to unseen workload patterns. The ShareGPT workload uses prompts derived from community-shared conversation~\cite{sharegpt_dataset} and yields 3{,}395 windows The Mixed workload combines heterogeneous requests under concurrent execution and yields 510 windows. Table~\ref{tab:rq1_ood} reports the results.\par

\subsection{Online validation and power capping}
\label{sec:setup:online-powercap}
For the \emph{online validation protocol}, the offline evaluation (Section~\ref{sec:rq1}) serves as a reference. It uses request features computed \textit{post-hoc} from completed logs and temporally aligned sensor recordings. We run the MLP concurrently with the LLM serving workload. Three processes run concurrently: vLLM serves Qwen2.5-7B-Instruct and handles requests from the workload generator; NVML polls the 18 GPU metrics at 1\,Hz; and the MLP prediction pipeline operates on a fixed 1-second tick. The CPU forward pass runs the trained MLP once per second. It takes the assembled NVML and request features and outputs 20 power estimates for the preceding second. Running the estimator on the CPU keeps its inference off the GPU that is serving the LLM. Requests that have started but are still unfinished at time $t$ count as active. \ps{} records ground-truth power at 20\,kHz throughout the run; predictions are evaluated \textit{post-hoc} by binning the \ps{} trace into 50\,ms windows aligned with the prediction timestamps.\par

To assess whether finer-grained power estimates improve DVFS-based power capping, the evaluation uses BatchDVFS~\cite{nabavinejad2022batchdvfs}. At each decision interval, the measured power is compared against the cap and the GPU clock frequency is adjusted by one discrete level up or down. We configure the controller with a power cap of 100\,W and $\alpha = 0.8$ (target band 80--100\,W). The GPU's frequency space is discretised into 5 representative clock levels: 300, 600, 750, 900, and 2{,}385\,MHz. Each experimental run submits 50 bursty vLLM requests. Four sensing configurations are compared: \textbf{NVML@3s} (raw NVML power every 3 seconds, the cadence used in the original BatchDVFS paper~\cite{nabavinejad2022batchdvfs}), \textbf{MLP@3s} and \textbf{MLP@1s} (MLP-predicted power every 3 or 1 seconds), and \textbf{\ps{}@1s} (ground-truth \ps{} power every 1 second, an upper bound). Because the default-clock training data does not capture the relationship between frequency and power, the MLP is retrained on DVFS-varied data: 100 bursty requests executed at each of the four throttled clock frequencies, combined with the original default-clock data, totalling 7{,}921 aligned windows; Section~\ref{sec:rq4} reports the effect of this retraining.

\section{Performance Evaluation}
\label{sec:evaluation}
The evaluation covers three aspects of the framework, each with its own \emph{evaluation metrics}. First, Section~\ref{sec:rq1} evaluates temporal super-resolution using power MAE, RMSE, $R^2$, relative energy error, and transition accuracy. Second, Section~\ref{sec:rq2} assesses per-request energy attribution using mean, median, and maximum absolute relative energy error. Third, Section~\ref{sec:rq3} evaluates power capping and the use of the estimator as a replacement for the power sensor.

\subsection{RQ1: Temporal super-resolution reconstruction}
\label{sec:rq1}

To assess the MLP's ability to reconstruct high-frequency power traces, we first evaluate the model offline on 1{,}047 held-out windows with post-hoc feature computation, using ZOH as the baseline (Table~\ref{tab:rq1_primary}). The MLP achieves $4.05\pm0.03$\,W MAE across five seeds, a 71\% improvement over NVML's 13.79\,W baseline, and reduces energy error from 15.89\% to $2.10\pm0.10$\%. The RMSE-to-MAE ratio of 2.7$\times$ confirms that most windows are predicted accurately, with errors concentrating in transition windows containing large power swings. Figure~\ref{fig:mlp_timeline} shows predictions tracking ground truth across the full power range and resolving sub-second dynamics. Figure~\ref{fig:freq_performance_loss} shows how reconstruction MAE varies with the selected output frequency.

\begin{table}[t]
\centering \footnotesize

\begin{tabular}{lcc}
\hline
\textbf{Metric} & \textbf{MLP} & \textbf{ZOH (NVML)} \\
\hline
MAE (W)              & \textbf{4.05 $\pm$ 0.03}  & 13.79 \\
RMSE (W)             & \textbf{10.83 $\pm$ 0.12} & 22.86 \\
$R^2$ (global)       & \textbf{0.923 $\pm$ 0.002} & 0.657 \\
Energy error (\%)    & \textbf{2.10 $\pm$ 0.10}  & 15.89 \\
\hline
\end{tabular}
\caption{Primary super-resolution results on the test set (1{,}047
windows), mean $\pm$ std.\ over 5 seeds. The MLP reduces MAE by 71\%
relative to the zero-order hold baseline.}
\label{tab:rq1_primary}
\end{table}

\begin{figure}[t]
  \centering
  \includegraphics[width=\columnwidth]{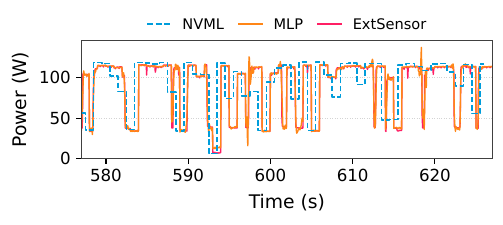}
  \caption{Timeline of MLP predictions, \ps{} ground truth, and
  raw NVML readings. The MLP successfully reconstructs sub-second power
  dynamics invisible to NVML's low sampling rate.}
  \label{fig:mlp_timeline}
\end{figure}

\paragraph{Transition analysis.}
We assess performance on distinct partitions of the test set by magnitude of the ground-truth power swing within each window. Reconstruction error is higher in windows with large power swings. For windows with ground-truth swings above 70\,W, the MLP achieves 11.5\,W MAE, compared with 4.05\,W across the full test set. In those windows, 68\% of predicted bins are within 10\,W of ground truth.

\begin{table}[H]
\centering \footnotesize
\begin{tabular}{lccc}
\hline
\textbf{Threshold} & \textbf{Windows} & \shortstack[c]{\textbf{Bins within}\\\textbf{10\,W (\%)}} & \shortstack[c]{\textbf{MLP}\\\textbf{MAE (W)}} \\
\hline
$>30$\,W & 345 & 71 & 10.3 \\
$>50$\,W & 339 & 71 & 10.4 \\
$>70$\,W & 267 & 68 & 11.5 \\
\hline
\end{tabular}
\caption{MLP performance on transition windows, stratified by swing magnitude.}
\label{tab:rq1_transitions}
\end{table}

\paragraph{Feature importance.}
To measure a feature's importance, we shuffle its values independently and recompute the MAE (Table~\ref{tab:rq1_feature_importance}). The \texttt{active\_fraction} feature dominates, contributing approximately 6$\times$ more than the highest-ranked NVML metric (\texttt{power\_draw\_w}, 4.03\,W)

\begin{table}[H]
\centering \footnotesize
\begin{tabular}{llr}
\hline
\textbf{Feature} & \textbf{Source} & \textbf{$\Delta$MAE (W)} \\
\hline
\texttt{active\_fraction}         & Request-level & 24.25 \\
\texttt{n\_ended\_this\_window}   & Request-level & 5.12 \\
\texttt{n\_started\_this\_window} & Request-level & 4.83 \\
\texttt{n\_active\_requests}      & Request-level & 4.82 \\
\texttt{power\_draw\_w}           & NVML          & 4.03 \\
\hline
\end{tabular}
\caption{Top five features by permutation importance, measured as the increase in MAE after shuffling each feature.}
\label{tab:rq1_feature_importance}
\end{table}

A group ablation study (Table~\ref{tab:rq1_group_ablation}) reports that request-level features alone (9.92\,W MAE) outperform the full set of 18 NVML features (30.62\,W), which in turn performs \emph{worse} than simply repeating the raw NVML reading (13.79\,W). Insights about these values can be found in Section~\ref{sec:discussion}.
The request-only model nevertheless demonstrates that application-level information drives most of the accuracy gain, while the full model's further improvement to $4.05\pm0.03$\,W shows that NVML features provide additional, complementary signal.

\begin{table}[H]
\centering \footnotesize
\begin{tabular}{lcc}
\hline
\textbf{Feature Set} & \textbf{Features} & \textbf{MAE (W)} \\
\hline
All 27 features               & 27 & \textbf{4.05 $\pm$ 0.03} \\
Request-level only             & 9  & 9.92 \\
NVML only                      & 18 & 30.62 \\
Raw NVML (ZOH baseline)        & -- & 13.79 \\
\hline
\end{tabular}
\caption{Group ablation. The combination of both feature groups achieves the best result.}
\label{tab:rq1_group_ablation}
\end{table}

\paragraph{Online validation.}
Using the online protocol of Section~\ref{sec:setup:online-powercap}, the MLP achieves 3.0\,W MAE against \ps{} ground truth, compared to 5.2\,W for raw NVML, and correctly tracks 29 of 31 power transitions exceeding 30\,W. The lower online MAE reflects a higher proportion of idle windows in this run rather than better model performance, but the MLP's advantage over raw NVML clearly persists and live feature extraction does not degrade accuracy.

\subsection{RQ2: Per-request energy attribution}
\label{sec:rq2}

Accurate per-request energy attribution is essential for cost accounting, carbon footprinting, and fair billing in multi-tenant LLM services. Since the MLP reconstructs sub-second power dynamics that NVML averages away, we evaluate whether this improved temporal resolution also yields more accurate energy totals when aggregated at the per-request level, integrating power over each request's duration using \ps{} ground truth (20\,Hz), MLP predictions (20\,Hz), and raw NVML readings (1\,Hz ZOH).

For each of the 1{,}187 requests overlapping the test set, we sum the mean GPU power in each overlapping window multiplied by the overlap duration. Energy consumed during concurrent requests is counted in each request's total.
The MLP reduces mean absolute relative energy error from 14.33\% with NVML to 1.55\%, an 89\% reduction (Table~\ref{tab:rq2_energy}). Among the duration groups, NVML has the highest error for short requests ($<$0.3\,s) at 18.31\%, consistent with its averaging window smoothing sub-second power variations. The MLP reduces this error to 2.07\%. Across workload patterns, NVML has the highest error for batched requests (27.77\%), consistent with temporal averaging smoothing rapid power fluctuations during concurrent arrivals. The MLP reduces this error to 2.17\%. Appendix~\ref{app:energy-error} reports the full breakdowns by duration and workload pattern; and Section~\ref{sec:discussion} provides further interpretation of the results.

\begin{table}[H]
\centering \footnotesize
\begin{tabular}{lcc}
\hline
\textbf{Metric} & \textbf{NVML} & \textbf{MLP} \\
\hline
Mean $|$energy error$|$ (\%)     & 14.33 & \textbf{1.55} \\
Median $|$energy error$|$ (\%)  & 7.73  & \textbf{0.88} \\
Max $|$energy error$|$ (\%)     & 100.43 & \textbf{11.02} \\
\hline
\end{tabular}
\caption{Per-request energy attribution accuracy across 1{,}187 requests.}
\label{tab:rq2_energy}
\end{table}

\subsection{RQ3: Impact of high-resolution measurements and software-defined estimates on power management}
\label{sec:rq3}

\subsubsection{High-resolution power measurements impact}
In the original BatchDVFS work of \citeauthor{nabavinejad2022batchdvfs} it was noted that NVML's one-second sampling interval ``sometimes leads to missing the pow\-er consumption spikes''. They conjectured that higher-frequency sensors ``can help our approach to yield even better results''~\cite{nabavinejad2022batchdvfs}. This RQ tests that hypothesis.\par

To isolate the sensing effect, we first re-bin a single \ps{} trace collected at default clocks (no DVFS active) at three temporal resolutions.
Only 8 of the 20 one-second windows containing a 50\,ms exceedance also exceeded the cap when averaged over one second (Figure~\ref{fig:batchdvfs_resolution_visibility}, with the full breakdown in Appendix~\ref{app:rq3}).

\begin{table}[H]
\centering
\caption{BatchDVFS controller performance under different sensing
configurations, with violations measured at 50\,ms granularity against
a 100\,W power cap.}
\label{tab:rq3_batchdvfs}
\footnotesize
\setlength{\tabcolsep}{0pt}
\begin{tabular*}{\columnwidth}{@{\extracolsep{\fill}}lcccc}
\toprule
\textbf{Mode} &
\shortstack[c]{\textbf{Violations}\\\textbf{(\%)} $\downarrow$} &
\shortstack[c]{\textbf{Viol.\ energy}\\\textbf{(J/s)} $\downarrow$} &
\shortstack[c]{\textbf{Mean}\\\textbf{power (W)}} &
\shortstack[c]{\textbf{Clock}\\\textbf{changes}} \\
\midrule
NVML @ 3\,s & 9.1          & 0.96          & 42.0 & 12 \\
MLP @ 3\,s  & 19.6         & 2.28          & 54.9 & 24 \\
MLP @ 1\,s  & 14.7         & 1.54          & 53.0 & 64 \\
\ps{} @ 1\,s  & \textbf{2.0} & \textbf{0.30} & 54.9 & 18 \\
\bottomrule
\end{tabular*}
\end{table}

Among the software configurations, \texttt{NVML@3s} has the lowest violation rate and violation energy, with mean power of 42.0\,W and the GPU at maximum clock frequency at approximately 80\% of controller decision points (Table~\ref{tab:rq3_batchdvfs}). \texttt{\ps{}@1s} achieves the lowest overall violation rate (2.0\%) at 54.9\,W mean power. Both MLP configurations reach mean power comparable to \ps{} (53--55\,W), with higher violation rates and greater cumulative violation energy than both \texttt{\ps{}@1s} and \texttt{NVML@3s}.

\paragraph{Isolating cadence from sensing resolution.}
To disentangle the sensing fidelity (\texttt{NVML@3s}) from decision cadence (\texttt{\ps{}@1s}), we replay the 1\,Hz readings from \texttt{NVML@3s} through BatchDVFS at a 1-second decision interval. The faster replay detects 2 of 8 spikes versus 0 of 8 at the original cadence and requests 128 clock changes versus 12 (Table~\ref{tab:cadence_isolation}). The replay holds the power trace fixed, so it measures changes in controller decisions only.

\begin{table}[H]
\centering
\caption{BatchDVFS decisions at different cadences with 1 Hz NVML input}
\label{tab:cadence_isolation}
\footnotesize
\setlength{\tabcolsep}{0pt}
\begin{tabular*}{\columnwidth}{@{\extracolsep{\fill}}lcc}
\toprule
\textbf{Configuration} &
\shortstack[c]{\textbf{Spike}\\\textbf{detection}} &
\shortstack[c]{\textbf{Clock}\\\textbf{changes}} \\
\midrule
NVML @ 3\,s       & 0/8 \phantom{0}(0\%) & 12  \\
NVML @ 1\,s (sim) & 2/8 (25\%)           & 128 \\
\bottomrule
\end{tabular*}
\end{table}

\subsubsection{The MLP as a Sensor Replacement}
\label{sec:rq4}
The original MLP, trained exclusively on default-clock data, underperforms under DVFS. Retraining on data collected across all five clock levels (Section~\ref{sec:setup:online-powercap}, 7{,}921 windows) restores accuracy to $3.65\pm0.05$\,W full-test MAE and 1.83\,W on the DVFS-specific subset (Table~\ref{tab:rq4_retraining}), supporting the value of training across more clock levels. The retraining comparison does not isolate the effect of training-data diversity from model capacity. On the active subset ($>$40\,W), the retrained MLP's advantage over NVML narrows to 4.8\,W vs.\ 5.7\,W, a much smaller gap than the 5.0\,W vs.\ 16.3\,W gap observed at default clocks.

\begin{table}[H]
\centering
\caption{MLP accuracy before and after retraining on DVFS-varied data.}
\label{tab:rq4_retraining}
\footnotesize
\setlength{\tabcolsep}{0pt}
\begin{tabular*}{\columnwidth}{@{\extracolsep{\fill}}lcc}
\toprule
\textbf{Model} &
\shortstack[c]{\textbf{Full test}\\\textbf{MAE (W)} $\downarrow$} &
\shortstack[c]{\textbf{DVFS subset}\\\textbf{MAE (W)} $\downarrow$} \\
\midrule
Original (default clock only) & 9.42                     & --            \\
Retrained (5 clock levels)    & \textbf{3.65 $\pm$ 0.05} & \textbf{1.83} \\
\bottomrule
\end{tabular*}
\end{table}

\paragraph{Feature lag.}
In a real-time deployment, the MLP's input features are necessarily stale, with NVML metrics reflecting the \emph{previous} sensing interval rather than the current one. With perfectly aligned features, the MLP achieves 6.4\,W MAE with near-zero bias ($+0.8$\,W); at runtime, feature staleness increases MAE to 9.7\,W with a positive bias of $+1.9$\,W, meaning the model systematically over-predicts because it still ``sees'' the previous interval's utilisation level. An artificial-lag sweep confirms the pattern (Table~\ref{tab:rq4_lag}).
Raw NVML itself shows an \emph{opposite}-signed bias during DVFS operation ($-3.5$\,W), systematically under-reporting power after a clock decrease, which helps explain why NVML-based controllers under-detect violations.

\paragraph{Simulated controller decisions.}
Replaying 177 decision timestamps from the \texttt{MLP@1s} run against four sensing inputs through the same stateful BatchDVFS decision logic isolates the cost of sensing accuracy on control quality (Table~\ref{tab:rq4_decisions}). With aligned features, the MLP achieves 79\% correct decisions and detects 72\% of the 36 \ps{}-logged violations, a substantial improvement over NVML's 72\%
decisions
and only 42\% violation detection. At runtime (with feature lag), MLP accuracy drops to 69\% correct decisions but still detects 64\% of violations, outperforming NVML's 42\% detection rate.

\begin{table}[t]
\centering
\caption{Open-loop counterfactual replay on the MLP@1\,s trace (177
timestamps, 36 \ps{} violations). \ps{} serves as the reference.}
\label{tab:rq4_decisions}
\footnotesize
\setlength{\tabcolsep}{0pt}
\begin{tabular*}{\columnwidth}{@{\extracolsep{\fill}}lccc}
\toprule
\textbf{Sensing} &
\shortstack[c]{\textbf{Correct}\\\textbf{decisions} $\uparrow$} &
\shortstack[c]{\textbf{Violation}\\\textbf{detection} $\uparrow$} &
\shortstack[c]{\textbf{Clock}\\\textbf{changes}} \\
\midrule
MLP aligned  & \textbf{139/177 (79\%)} & \textbf{26/36 (72\%)} & 60 \\
NVML direct  & 128/177 (72\%)          & 15/36 (42\%)          & 36 \\
MLP runtime  & 122/177 (69\%)          & 23/36 (64\%)          & 64 \\
\midrule
\ps{} (reference) & 177/177 (100\%)      & 36/36 (100\%)         & 72 \\
\bottomrule
\end{tabular*}
\end{table}

The gap between MLP-aligned (79\%) and \ps{} (100\%) shows decision disagreement with the reference even with aligned inputs. The additional gap from aligned to runtime (79\% to 69\%) reflects the effect of feature lag in this replay. These results suggest that reducing feature lag is as important as improving model accuracy for closing the remaining gap to \ps{}. Figure~\ref{fig:batchdvfs_feature_lag} shows how reconstruction error varies with feature lag.

\begin{figure}[H]
  \centering
  \includegraphics[width=0.9\columnwidth]{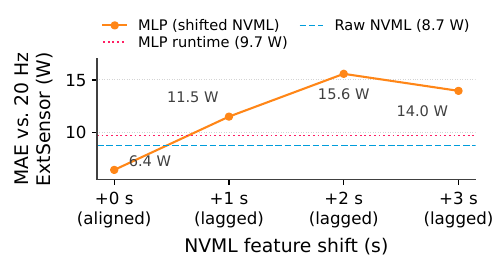}
  \caption{MLP accuracy degrades with increasing feature lag; raw NVML
  shows an opposite-signed (negative) bias.}
  \label{fig:batchdvfs_feature_lag}
\end{figure}

\section{Discussion}
\label{sec:discussion}

In this section, we summarise four key findings from our evaluation and discuss their implications.

\noindent\textbf{Finding 1: The temporal resolution is enhanced by  the request level features.}
\texttt{active\_fraction} was the strongest predictor of sub-second power. The NVML-only model underperformed ZOH, underscoring the value of request timing. NVML provides the average power over each second, while the request log indicates when within that second the GPU was active. Our method is therefore closer to sensor fusion than to classical super-resolution, and it cannot reconstruct power variations that are not reflected in request events.
\emph{Implication:} the method requires no additional hardware. It uses NVML telemetry and timestamped request events, which other serving engines can provide.

\noindent\textbf{Finding 2: Finer power estimates improve per-request energy accounting.}
The MLP reduces energy-estimation error for short and batched requests (Section~\ref{sec:rq2}). This is consistent with \citeauthor{yang2024accurate}'s~\cite{yang2024accurate} findings on NVML's limitations for short CUDA kernels.
\emph{Implication:} the estimator supports workload characterisation and energy accounting over request lifetimes. Dividing energy among concurrent requests, as required for billing in multi-tenant services, remains future work.

\noindent\textbf{Finding 3: One-second averaging masks brief power-cap exceedances.}
Re-binning the \ps{} trace shows how one-second averaging masks brief exceedances (Figure~\ref{fig:batchdvfs_resolution_visibility}). Of the tested closed-loop configurations, the \ps{}-driven controller had the lowest violation rate (Table~\ref{tab:rq3_batchdvfs}).
\emph{Implication:} finer sensing can reveal exceed\-ances hidden by averaging \citeauthor{nabavinejad2022batchdvfs}

\noindent\textbf{Finding 4: Model error and feature lag limit MLP in closed-loop control.}
Replacing the sensor with the MLP did not improve closed-loop power capping (Table~\ref{tab:rq3_batchdvfs}). In replay, the lagged MLP detected more violations than NVML but agreed less often with the reference controller (Table~\ref{tab:rq4_decisions}).
\emph{Implication:} closed-loop experiments should assess how runtime feature lag affects control decisions alongside average MAE and test three potential mitigations: using the commanded GPU clock frequency as an input, training on data collected during clock transitions, and adding rate-of-change features.

\section{Threats to Validity}
\label{sec:threats}
We distinguish between the generality of the method and that of the trained model. The method, which fuses coarse power telemetry with serving-engine events, does not depend on our specific setup. The trained model does, and we expect that it must be retrained when the hardware or workload changes.

\noindent\textbf{Construct validity.}
We use \ps{} as ground truth, which samples at 20\,kHz with sub-1\% measurement uncertainty. We report reconstruction accuracy mainly as MAE, which can hide large errors in a small number of windows. We therefore also report RMSE and results on transition windows (Table~\ref{tab:rq1_transitions}). Under the per-request energy definition (Section~\ref{sec:rq2}), billing in multi-tenant services would require allocating shared GPU energy among concurrent requests.

\noindent\textbf{Internal validity.}
The cadence and decision experiments replay recorded traces, so we can assess controller decisions but cannot observe how the simulated clock changes would affect power. We identified the lag between commanded GPU clock changes and NVML updates \textit{post hoc} and corrected for it only in the aligned replay. During clock transitions, the simulated runtime power estimates therefore reflect the combined effects of model error and stale telemetry. Several DVFS results rest on small numbers of e\-vents: 36 violations and 177 decisions in the decision replay, and 8 spikes in the cadence replay. Table~\ref{tab:rq3_batchdvfs} compares separate closed-loop runs, so observed differences may also reflect run-to-run variation.

\noindent\textbf{External validity.}
All experiments were conducted on a single NVIDIA RTX~A4000 GPU in one node. We did not evaluate variation between individual GPUs of the same model, which may introduce a constant offset in the predictions. We also did not evaluate multi-GPU deployments, multi-tenant settings, or MIG partitioning, nor other GPU architectures. NVML sampling and averaging behaviour differs between GPU generations~\cite{yang2024accurate}, as do idle power, peak power, and the relation between clock frequency and power. We therefore do not expect the trained model to transfer across architectures, although the feature set and training pipeline do. We evaluated only vLLM, serving Qwen2.5-7B-Instruct with synthetic prompts whose token lengths follow BurstGPT~\cite{wang2024burstgpt} and a designed bursty arrival process, with a single workload per GPU. Other serving engines, such as TensorRT-LLM or SGLang, use different batching and scheduling strategies, which change the power profile within a second. Our request features are defined independently of the engine, but they require the engine to expose equivalent timestamped events.

\section{Conclusions and Future Work} \label{sec:conclusion}
Accurate, fine-grained power measurement is a prerequisite for energy accounting and power management in LLM serving, yet the built-in GPU telemetry (NVML) reports power only once per second.
In this paper, we investigated whether software-defined temporal super-resolution can overcome this limitation without hardware augmentation. We use a high-resolution hardware sensor (\ps{}) only once, to train a lightweight model offline; at runtime, the model requires only 1\,Hz NVML readings and vLLM request metadata to reconstruct 20\,Hz power traces, reducing MAE by 71\% compared with NVML.
The reconstructed traces reduce per-request energy error from 14.33\% to 1.55\%, with the largest gains for short and batch requests, making the approach directly usable for energy accounting. For power capping, we demonstrated that 1\,Hz sensing misses most short power-cap violations. The model detects more violations than NVML, but model error and the one-second lag of NVML features after clock changes currently limit its use in closed-loop control.

Future work will extend the approach to multi-GPU and distributed inference, adapt the estimator online to workload drift, and validate it on other GPU architectures.
We also plan to compare against existing approaches that improve NVML-based energy measurement as additional baselines on the same LLM serving workloads.

\begin{acks}
This work is funded by the European Union's Horizon Europe research and innovation programme under the GreenDIGIT project (grant agreement No.~101131207).
We acknowledge the use of LLM-based tools in the preparation of this work. These tools assisted in portions of the experimental pipeline, with data analysis and plotting, and with improving the language of the writing. All experimental results and analyses were reviewed and verified by the authors, who take full responsibility for the accuracy and integrity of the content presented in this paper.
\end{acks}

\bibliographystyle{ACM-Reference-Format}
\bibliography{thesis/references}


\begin{thebibliography}{32}


\ifx \showCODEN    \undefined \def \showCODEN     #1{\unskip}     \fi
\ifx \showISBNx    \undefined \def \showISBNx     #1{\unskip}     \fi
\ifx \showISBNxiii \undefined \def \showISBNxiii  #1{\unskip}     \fi
\ifx \showISSN     \undefined \def \showISSN      #1{\unskip}     \fi
\ifx \showLCCN     \undefined \def \showLCCN      #1{\unskip}     \fi
\ifx \shownote     \undefined \def \shownote      #1{#1}          \fi
\ifx \showarticletitle \undefined \def \showarticletitle #1{#1}   \fi
\ifx \showURL      \undefined \def \showURL       {\relax}        \fi
\providecommand\bibfield[2]{#2}
\providecommand\bibinfo[2]{#2}
\providecommand\natexlab[1]{#1}
\providecommand\showeprint[2][]{arXiv:#2}

\bibitem[Adhinarayanan et~al\mbox{.}(2016)]%
        {adhinarayanan2016online}
\bibfield{author}{\bibinfo{person}{Vignesh Adhinarayanan},
  \bibinfo{person}{Balaji Subramaniam}, {and} \bibinfo{person}{Wu-chun Feng}.}
  \bibinfo{year}{2016}\natexlab{}.
\newblock \showarticletitle{Online Power Estimation of Graphics Processing
  Units}. In \bibinfo{booktitle}{\emph{Proceedings of the 16th IEEE/ACM
  International Symposium on Cluster, Cloud and Grid Computing (CCGrid 2016)}}.
  \bibinfo{publisher}{IEEE}, \bibinfo{pages}{245--254}.
\newblock
\href{https://doi.org/10.1109/CCGrid.2016.93}{doi:\nolinkurl{10.1109/CCGrid.2016.93}}


\bibitem[Agency(2023)]%
        {IEA2023_datacenter}
\bibfield{author}{\bibinfo{person}{International~Energy Agency}.}
  \bibinfo{year}{2023}\natexlab{}.
\newblock \bibinfo{title}{Data Centres and Data Transmission Networks --
  Analysis and Forecasts}.
\newblock
  \bibinfo{howpublished}{\url{https://www.iea.org/energy-system/buildings/data-centres-and-data-transmission-networks}}.
\newblock
\shownote{Accessed: 2026-06-30}.
\newblock


\bibitem[{anon8231489123}({[n.\,d.]})]%
        {sharegpt_dataset}
\bibfield{author}{\bibinfo{person}{{anon8231489123}}.}
  \bibinfo{year}{[n.\,d.]}\natexlab{}.
\newblock \bibinfo{title}{{ShareGPT Vicuna Unfiltered}}.
\newblock \bibinfo{howpublished}{Hugging Face dataset}.
\newblock
\shownote{File: \texttt{ShareGPT\_V3\_unfiltered\_cleaned\_split.json}}.
\newblock
\urldef\tempurl%
\url{https://huggingface.co/datasets/anon8231489123/ShareGPT_Vicuna_unfiltered/blob/main/ShareGPT_V3_unfiltered_cleaned_split.json}
\showURL{%
\tempurl}


\bibitem[Arafa et~al\mbox{.}(2020)]%
        {arafa2020verified}
\bibfield{author}{\bibinfo{person}{Y. Arafa} {et~al\mbox{.}}}
  \bibinfo{year}{2020}\natexlab{}.
\newblock \showarticletitle{Verified Instruction-Level Energy Consumption
  Measurement for {NVIDIA} {GPUs}}. In \bibinfo{booktitle}{\emph{Proceedings of
  the 2020 ACM/IEEE International Conference on Computing Frontiers (CF '20)}}.
\newblock
\href{https://doi.org/10.1145/3387902.3392613}{doi:\nolinkurl{10.1145/3387902.3392613}}


\bibitem[Braun et~al\mbox{.}(2021)]%
        {braun2021simplemodel}
\bibfield{author}{\bibinfo{person}{L. Braun}, \bibinfo{person}{S. Nikas},
  \bibinfo{person}{C. Song}, \bibinfo{person}{V. Heuveline}, {and}
  \bibinfo{person}{H. Fr{\"o}ning}.} \bibinfo{year}{2021}\natexlab{}.
\newblock \showarticletitle{A Simple Model for Portable and Fast Prediction of
  Execution Time and Power Consumption of {GPU} Kernels}.
\newblock \bibinfo{journal}{\emph{ACM Transactions on Architecture and Code
  Optimization}} \bibinfo{volume}{18}, \bibinfo{number}{1}, Article
  \bibinfo{articleno}{16} (\bibinfo{year}{2021}).
\newblock
\href{https://doi.org/10.1145/3431731}{doi:\nolinkurl{10.1145/3431731}}


\bibitem[Burtscher et~al\mbox{.}(2014)]%
        {burtscher2014gpu_power}
\bibfield{author}{\bibinfo{person}{Martin Burtscher}, \bibinfo{person}{Ivan
  Zecena}, {and} \bibinfo{person}{Ziliang Zong}.}
  \bibinfo{year}{2014}\natexlab{}.
\newblock \showarticletitle{Measuring {GPU} Power with the {K20} Built-In
  Sensor}. In \bibinfo{booktitle}{\emph{Proceedings of the Workshop on General
  Purpose Processing Using GPUs (GPGPU@ASPLOS)}}.
\newblock
\href{https://doi.org/10.1145/2588768.2576783}{doi:\nolinkurl{10.1145/2588768.2576783}}


\bibitem[Cai et~al\mbox{.}(2017)]%
        {cai2017neuralpower}
\bibfield{author}{\bibinfo{person}{E. Cai}, \bibinfo{person}{D.-C. Juan},
  \bibinfo{person}{D. Stamoulis}, {and} \bibinfo{person}{D. Marculescu}.}
  \bibinfo{year}{2017}\natexlab{}.
\newblock \showarticletitle{NeuralPower: Predict and Deploy Energy-Efficient
  Convolutional Neural Networks}. In \bibinfo{booktitle}{\emph{Proceedings of
  the 9th Asian Conference on Machine Learning (ACML 2017)}}
  \emph{(\bibinfo{series}{Proceedings of Machine Learning Research},
  Vol.~\bibinfo{volume}{77})}. \bibinfo{pages}{622--637}.
\newblock
\urldef\tempurl%
\url{http://proceedings.mlr.press/v77/cai17a.html}
\showURL{%
\tempurl}


\bibitem[Choukse et~al\mbox{.}(2025)]%
        {choukse2025powerstabilization}
\bibfield{author}{\bibinfo{person}{Esha Choukse}, \bibinfo{person}{Brijesh
  Warrier}, \bibinfo{person}{Scot Heath}, \bibinfo{person}{Luz Belmont},
  \bibinfo{person}{April Zhao}, {et~al\mbox{.}}}
  \bibinfo{year}{2025}\natexlab{}.
\newblock \showarticletitle{Power Stabilization for {AI} Training Datacenters}.
\newblock \bibinfo{journal}{\emph{arXiv preprint arXiv:2508.14318}}
  (\bibinfo{year}{2025}).
\newblock


\bibitem[Constantinescu and Atienza(2026)]%
        {constantinescu2026gridpilot}
\bibfield{author}{\bibinfo{person}{Denisa-Andreea Constantinescu} {and}
  \bibinfo{person}{David Atienza}.} \bibinfo{year}{2026}\natexlab{}.
\newblock \showarticletitle{GridPilot: Real-Time Grid-Responsive Control for
  {AI} Supercomputers}.
\newblock \bibinfo{journal}{\emph{arXiv preprint arXiv:2605.26384}}
  (\bibinfo{year}{2026}).
\newblock
\urldef\tempurl%
\url{https://arxiv.org/abs/2605.26384}
\showURL{%
\tempurl}


\bibitem[Dash et~al\mbox{.}(2024)]%
        {dash2024automated}
\bibfield{author}{\bibinfo{person}{Pranab Dash}, \bibinfo{person}{Y.~Charlie
  Hu}, {and} \bibinfo{person}{Abhilash Jindal}.}
  \bibinfo{year}{2024}\natexlab{}.
\newblock \showarticletitle{Automated {PMC}-based Power Modeling Methodology
  for Modern Mobile {GPUs}}. In \bibinfo{booktitle}{\emph{2024 IEEE
  International Symposium on Performance Analysis of Systems and Software
  (ISPASS)}}. \bibinfo{publisher}{IEEE}.
\newblock
\urldef\tempurl%
\url{https://ieeexplore.ieee.org/document/10590051}
\showURL{%
\tempurl}


\bibitem[Fernandez et~al\mbox{.}(2025)]%
        {fernandez2025acl}
\bibfield{author}{\bibinfo{person}{J. Fernandez}, \bibinfo{person}{C. Na},
  \bibinfo{person}{V. Tiwari}, \bibinfo{person}{Y. Bisk}, \bibinfo{person}{S.
  Luccioni}, {and} \bibinfo{person}{E. Strubell}.}
  \bibinfo{year}{2025}\natexlab{}.
\newblock \showarticletitle{Energy Considerations of Large Language Model
  Inference and Efficiency Optimizations}. In
  \bibinfo{booktitle}{\emph{Proceedings of the 63rd Annual Meeting of the
  Association for Computational Linguistics (ACL 2025), Volume 1: Long
  Papers}}. \bibinfo{pages}{32556--32569}.
\newblock
\href{https://doi.org/10.18653/v1/2025.acl-long.1563}{doi:\nolinkurl{10.18653/v1/2025.acl-long.1563}}


\bibitem[Gu et~al\mbox{.}(2023)]%
        {gu2023_energysched}
\bibfield{author}{\bibinfo{person}{Diandian Gu}, \bibinfo{person}{Xintong Xie},
  \bibinfo{person}{Gang Huang}, \bibinfo{person}{Xin Jin}, {and}
  \bibinfo{person}{Xuanzhe Liu}.} \bibinfo{year}{2023}\natexlab{}.
\newblock \bibinfo{title}{Energy-Efficient {GPU} Clusters Scheduling for Deep
  Learning}.
\newblock
\showeprint[arxiv]{2304.06381}
\urldef\tempurl%
\url{https://arxiv.org/abs/2304.06381}
\showURL{%
\tempurl}


\bibitem[Kakolyris et~al\mbox{.}(2025)]%
        {kakolyris2025throttllem}
\bibfield{author}{\bibinfo{person}{Andreas~Kosmas Kakolyris},
  \bibinfo{person}{Dimosthenis Masouros}, \bibinfo{person}{Petros Vavaroutsos},
  \bibinfo{person}{Sotirios Xydis}, {and} \bibinfo{person}{Dimitrios Soudris}.}
  \bibinfo{year}{2025}\natexlab{}.
\newblock \showarticletitle{throttLL'eM: Predictive {GPU} Throttling for Energy
  Efficient {LLM} Inference Serving}. In \bibinfo{booktitle}{\emph{Proceedings
  of the 2025 IEEE International Symposium on High-Performance Computer
  Architecture (HPCA '25)}}. \bibinfo{publisher}{IEEE}, \bibinfo{address}{Las
  Vegas, NV, USA}.
\newblock
\urldef\tempurl%
\url{https://ieeexplore.ieee.org/document/10946751}
\showURL{%
\tempurl}


\bibitem[Kandiah et~al\mbox{.}(2021)]%
        {kandiah2021accelwattch}
\bibfield{author}{\bibinfo{person}{Vijay Kandiah}, \bibinfo{person}{Scott
  Peverelle}, \bibinfo{person}{Mahmoud Khairy}, \bibinfo{person}{Junrui Pan},
  \bibinfo{person}{Amogh Manjunath}, \bibinfo{person}{Timothy~G. Rogers},
  \bibinfo{person}{Tor~M. Aamodt}, {and} \bibinfo{person}{Nikos Hardavellas}.}
  \bibinfo{year}{2021}\natexlab{}.
\newblock \showarticletitle{AccelWattch: A Power Modeling Framework for Modern
  {GPUs}}. In \bibinfo{booktitle}{\emph{Proceedings of the 54th Annual IEEE/ACM
  International Symposium on Microarchitecture (MICRO-54)}}.
\newblock
\href{https://doi.org/10.1145/3466752.3480063}{doi:\nolinkurl{10.1145/3466752.3480063}}


\bibitem[Kwon et~al\mbox{.}(2023)]%
        {kwon2023vllm}
\bibfield{author}{\bibinfo{person}{Woosuk Kwon}, \bibinfo{person}{Zhuohan Li},
  \bibinfo{person}{Siyuan Zhuang}, \bibinfo{person}{Ying Sheng},
  \bibinfo{person}{Lianmin Zheng}, \bibinfo{person}{Cody~Hao Yu},
  \bibinfo{person}{Joseph~E. Gonzalez}, \bibinfo{person}{Hao Zhang}, {and}
  \bibinfo{person}{Ion Stoica}.} \bibinfo{year}{2023}\natexlab{}.
\newblock \showarticletitle{Efficient Memory Management for Large Language
  Model Serving with PagedAttention}. In \bibinfo{booktitle}{\emph{Proceedings
  of the ACM Symposium on Operating Systems Principles (SOSP 2023)}}.
\newblock
\href{https://doi.org/10.1145/3600006.3613165}{doi:\nolinkurl{10.1145/3600006.3613165}}


\bibitem[Leng et~al\mbox{.}(2013)]%
        {leng2013gpu_power}
\bibfield{author}{\bibinfo{person}{J. Leng}, \bibinfo{person}{T. Hetherington},
  \bibinfo{person}{A. ElTantawy}, \bibinfo{person}{S. Gilani},
  \bibinfo{person}{N. Kim}, \bibinfo{person}{T. Aamodt}, {and}
  \bibinfo{person}{V.~Janapa Reddi}.} \bibinfo{year}{2013}\natexlab{}.
\newblock \showarticletitle{{GPUWattch}: Enabling Energy Optimizations in
  {GPGPUs}}. In \bibinfo{booktitle}{\emph{Proceedings of the 40th Annual
  International Symposium on Computer Architecture (ISCA 2013)}}.
\newblock
\href{https://doi.org/10.1145/2485922.2485964}{doi:\nolinkurl{10.1145/2485922.2485964}}


\bibitem[May et~al\mbox{.}(2024)]%
        {may2024dynasplit}
\bibfield{author}{\bibinfo{person}{D. May}, \bibinfo{person}{A. Tundo},
  \bibinfo{person}{S. Ilager}, {and} \bibinfo{person}{I. Brandic}.}
  \bibinfo{year}{2024}\natexlab{}.
\newblock \bibinfo{title}{DynaSplit: A Hardware-Software Co-Design Framework
  for Energy-Aware Inference on Edge}.
\newblock
\showeprint[arxiv]{2410.23881}
\urldef\tempurl%
\url{https://arxiv.org/abs/2410.23881}
\showURL{%
\tempurl}


\bibitem[Nabavinejad et~al\mbox{.}(2022)]%
        {nabavinejad2022batchdvfs}
\bibfield{author}{\bibinfo{person}{S.~Morteza Nabavinejad},
  \bibinfo{person}{Sherief Reda}, {and} \bibinfo{person}{Masoumeh Ebrahimi}.}
  \bibinfo{year}{2022}\natexlab{}.
\newblock \showarticletitle{Coordinated Batching and {DVFS} for {DNN} Inference
  on {GPU} Accelerators}.
\newblock \bibinfo{journal}{\emph{IEEE Transactions on Parallel and Distributed
  Systems}} \bibinfo{volume}{33}, \bibinfo{number}{10} (\bibinfo{year}{2022}),
  \bibinfo{pages}{2496--2508}.
\newblock
\href{https://doi.org/10.1109/TPDS.2022.3144614}{doi:\nolinkurl{10.1109/TPDS.2022.3144614}}


\bibitem[{NVIDIA Corporation}(2024)]%
        {nvidia_nvml_doc}
\bibfield{author}{\bibinfo{person}{{NVIDIA Corporation}}.}
  \bibinfo{year}{2024}\natexlab{}.
\newblock \bibinfo{title}{{NVIDIA Management Library (NVML) API Reference
  Guide}}.
\newblock
  \bibinfo{howpublished}{\url{https://docs.nvidia.com/deploy/nvml-api/index.html}}.
\newblock
\shownote{Accessed: 2025-12-12}.
\newblock


\bibitem[{NVIDIA Corporation}(2025)]%
        {nvidia_cupti_doc}
\bibfield{author}{\bibinfo{person}{{NVIDIA Corporation}}.}
  \bibinfo{year}{2025}\natexlab{}.
\newblock \bibinfo{title}{{CUDA Profiling Tools Interface (CUPTI)
  Documentation}}.
\newblock
  \bibinfo{howpublished}{\url{https://docs.nvidia.com/cupti/overview/overview.html}}.
\newblock
\shownote{Accessed: 2025-12-12}.
\newblock


\bibitem[Patel et~al\mbox{.}(2024a)]%
        {patel2024asplos}
\bibfield{author}{\bibinfo{person}{Pratyush Patel}, \bibinfo{person}{Esha
  Choukse}, \bibinfo{person}{Chaojie Zhang}, \bibinfo{person}{{\'{I}}{\~{n}}igo
  Goiri}, \bibinfo{person}{Brijesh Warrier}, \bibinfo{person}{Nithish
  Mahalingam}, {and} \bibinfo{person}{Ricardo Bianchini}.}
  \bibinfo{year}{2024}\natexlab{a}.
\newblock \showarticletitle{Characterizing Power Management Opportunities for
  {LLMs} in the Cloud}. In \bibinfo{booktitle}{\emph{Proceedings of the 29th
  ACM International Conference on Architectural Support for Programming
  Languages and Operating Systems (ASPLOS 2024)}}.
\newblock
\href{https://doi.org/10.1145/3620666.3651329}{doi:\nolinkurl{10.1145/3620666.3651329}}


\bibitem[Patel et~al\mbox{.}(2024b)]%
        {patel2024splitwise}
\bibfield{author}{\bibinfo{person}{Pratyush Patel}, \bibinfo{person}{Esha
  Choukse}, \bibinfo{person}{Chaojie Zhang}, \bibinfo{person}{Aashaka Shah},
  \bibinfo{person}{{\'{I}}{\~{n}}igo Goiri}, \bibinfo{person}{Saeed Maleki},
  {and} \bibinfo{person}{Ricardo Bianchini}.} \bibinfo{year}{2024}\natexlab{b}.
\newblock \showarticletitle{Splitwise: Efficient Generative {LLM} Inference
  Using Phase Splitting}. In \bibinfo{booktitle}{\emph{Proceedings of the 51st
  Annual International Symposium on Computer Architecture (ISCA)}}.
  \bibinfo{publisher}{IEEE}, \bibinfo{pages}{118--132}.
\newblock
\href{https://doi.org/10.1109/ISCA59077.2024.00019}{doi:\nolinkurl{10.1109/ISCA59077.2024.00019}}


\bibitem[Samsi et~al\mbox{.}(2023)]%
        {samsi2023hpec}
\bibfield{author}{\bibinfo{person}{S. Samsi} {et~al\mbox{.}}}
  \bibinfo{year}{2023}\natexlab{}.
\newblock \showarticletitle{From Words to Watts: Benchmarking the Energy Costs
  of Large Language Model Inference}. In \bibinfo{booktitle}{\emph{2023 IEEE
  High Performance Extreme Computing Conference (HPEC)}}.
\newblock
\href{https://doi.org/10.1109/HPEC58863.2023.10363447}{doi:\nolinkurl{10.1109/HPEC58863.2023.10363447}}


\bibitem[Spaan et~al\mbox{.}(2026)]%
        {spaan2026kerneldvfs}
\bibfield{author}{\bibinfo{person}{Jeffrey Spaan}, \bibinfo{person}{Kuan-Hsun
  Chen}, {and} \bibinfo{person}{Ana-Lucia Varbanescu}.}
  \bibinfo{year}{2026}\natexlab{}.
\newblock \bibinfo{title}{Reducing Compute Waste in {LLM}s through Kernel-Level
  {DVFS}}.
\newblock
\showeprint[arxiv]{2601.08539}
\urldef\tempurl%
\url{https://arxiv.org/abs/2601.08539}
\showURL{%
\tempurl}


\bibitem[Stojkovic et~al\mbox{.}(2025)]%
        {stojkovic2025dynamo}
\bibfield{author}{\bibinfo{person}{Jovan Stojkovic}, \bibinfo{person}{Chaojie
  Zhang}, \bibinfo{person}{{\'{I}}{\~{n}}igo Goiri}, \bibinfo{person}{Josep
  Torrellas}, {and} \bibinfo{person}{Esha Choukse}.}
  \bibinfo{year}{2025}\natexlab{}.
\newblock \showarticletitle{DynamoLLM: Designing {LLM} Inference Clusters for
  Performance and Energy Efficiency}. In \bibinfo{booktitle}{\emph{Proceedings
  of the 2025 IEEE International Symposium on High-Performance Computer
  Architecture (HPCA '25)}}. \bibinfo{publisher}{IEEE}, \bibinfo{address}{Las
  Vegas, NV, USA}.
\newblock
\urldef\tempurl%
\url{https://ieeexplore.ieee.org/document/10946802}
\showURL{%
\tempurl}


\bibitem[van~der Vlugt et~al\mbox{.}(2025)]%
        {vanderVlugt2025powersensor3}
\bibfield{author}{\bibinfo{person}{S. van~der Vlugt}, \bibinfo{person}{L.
  Oostrum}, \bibinfo{person}{G. Schoonderbeek}, \bibinfo{person}{B. van
  Werkhoven}, \bibinfo{person}{B. Veenboer}, \bibinfo{person}{K. Doekemeijer},
  {and} \bibinfo{person}{J.~W. Romein}.} \bibinfo{year}{2025}\natexlab{}.
\newblock \showarticletitle{PowerSensor3: A Fast and Accurate Open Source Power
  Measurement Tool}. In \bibinfo{booktitle}{\emph{Proceedings of the 2025 IEEE
  International Symposium on Performance Analysis of Systems and Software
  (ISPASS)}}.
\newblock
\href{https://doi.org/10.1109/ISPASS64960.2025.00028}{doi:\nolinkurl{10.1109/ISPASS64960.2025.00028}}


\bibitem[Wagner and Vashisth(2025)]%
        {wagner2025influence}
\bibfield{author}{\bibinfo{person}{Marco Wagner} {and} \bibinfo{person}{Devesh
  Vashisth}.} \bibinfo{year}{2025}\natexlab{}.
\newblock \showarticletitle{The Influence of Inaccurate {GPU} Power
  Measurements for Machine Learning Workloads in Industrial Applications}. In
  \bibinfo{booktitle}{\emph{Artificial Intelligence in HCI (AI-HCI 2025)}}
  \emph{(\bibinfo{series}{Lecture Notes in Artificial Intelligence},
  Vol.~\bibinfo{volume}{15822})}. \bibinfo{publisher}{Springer},
  \bibinfo{pages}{233--247}.
\newblock
\href{https://doi.org/10.1007/978-3-031-93429-2_16}{doi:\nolinkurl{10.1007/978-3-031-93429-2_16}}


\bibitem[Wang et~al\mbox{.}(2025)]%
        {wang2024burstgpt}
\bibfield{author}{\bibinfo{person}{Yuxin Wang}, \bibinfo{person}{Yuhan Chen},
  \bibinfo{person}{Zeyu Li}, \bibinfo{person}{Xueze Kang}, {et~al\mbox{.}}}
  \bibinfo{year}{2025}\natexlab{}.
\newblock \showarticletitle{BurstGPT: A Real-World Workload Dataset to Optimize
  {LLM} Serving Systems}. In \bibinfo{booktitle}{\emph{Proceedings of the 31st
  ACM SIGKDD Conference on Knowledge Discovery and Data Mining (KDD '25)}}.
\newblock
\href{https://doi.org/10.1145/3711896.3737413}{doi:\nolinkurl{10.1145/3711896.3737413}}


\bibitem[Wilhelm et~al\mbox{.}(2025)]%
        {wilhelm2025_euromlsys}
\bibfield{author}{\bibinfo{person}{Patrick Wilhelm}, \bibinfo{person}{Thorsten
  Wittkopp}, {and} \bibinfo{person}{Odej Kao}.}
  \bibinfo{year}{2025}\natexlab{}.
\newblock \showarticletitle{Beyond Test-Time Compute Strategies: Advocating
  Energy-per-Token in {LLM} Inference}. In
  \bibinfo{booktitle}{\emph{Proceedings of the 5th Workshop on Machine Learning
  and Systems (EuroMLSys '25)}}.
\newblock
\href{https://doi.org/10.1145/3721146.3721953}{doi:\nolinkurl{10.1145/3721146.3721953}}


\bibitem[Wilkins et~al\mbox{.}(2024)]%
        {wilkins2024hotcarbon}
\bibfield{author}{\bibinfo{person}{Grant Wilkins}, \bibinfo{person}{Srinivasan
  Keshav}, {and} \bibinfo{person}{Richard Mortier}.}
  \bibinfo{year}{2024}\natexlab{}.
\newblock \showarticletitle{Offline Energy-Optimal {LLM} Serving:
  Workload-Based Energy Models for {LLM} Inference on Heterogeneous Systems}.
  In \bibinfo{booktitle}{\emph{Proceedings of the 3rd ACM Workshop on
  Sustainable Computer Systems (HotCarbon '24)}}.
\newblock
\href{https://doi.org/10.1145/3727200.3727217}{doi:\nolinkurl{10.1145/3727200.3727217}}


\bibitem[Yang et~al\mbox{.}(2024)]%
        {yang2024accurate}
\bibfield{author}{\bibinfo{person}{Zeyu Yang}, \bibinfo{person}{Karel
  Ad{\'a}mek}, {and} \bibinfo{person}{Wesley Armour}.}
  \bibinfo{year}{2024}\natexlab{}.
\newblock \showarticletitle{Accurate and Convenient Energy Measurements for
  {GPUs}: A Detailed Study of {NVIDIA} {GPU}'s Built-In Power Sensor}. In
  \bibinfo{booktitle}{\emph{Proceedings of SC24: International Conference for
  High Performance Computing, Networking, Storage and Analysis}}.
  \bibinfo{pages}{307--323}.
\newblock
\href{https://doi.org/10.1109/SC41406.2024.00028}{doi:\nolinkurl{10.1109/SC41406.2024.00028}}


\bibitem[You et~al\mbox{.}(2023)]%
        {you2023zeus}
\bibfield{author}{\bibinfo{person}{J. You}, \bibinfo{person}{J.-W. Chung},
  {and} \bibinfo{person}{M. Chowdhury}.} \bibinfo{year}{2023}\natexlab{}.
\newblock \showarticletitle{Zeus: Understanding and Optimizing {GPU} Energy
  Consumption of {DNN} Training}. In \bibinfo{booktitle}{\emph{Proceedings of
  the 20th USENIX Symposium on Networked Systems Design and Implementation
  (NSDI 2023)}}.
\newblock
\urldef\tempurl%
\url{https://www.usenix.org/conference/nsdi23/presentation/you}
\showURL{%
\tempurl}


\end{thebibliography}

\appendix

\section{Appendix}
\label{sec:app}

\subsection{Feature Tables}
\label{app:feature_tables}

\begin{table}[H]
\centering
\caption{Request-level features computed from the vLLM request log.}
\label{tab:request_features}
\footnotesize
\setlength{\tabcolsep}{4pt}
\begin{tabularx}{\columnwidth}{@{}l>{\raggedright\arraybackslash}X@{}}
\toprule
\textbf{Feature} & \textbf{Description} \\
\midrule
\texttt{n\_active\_requests}            & Requests in flight during the window \\
\texttt{n\_started\_this\_window}       & Requests that started in $[t{-}1, t)$ \\
\texttt{n\_ended\_this\_window}         & Requests that completed in $[t{-}1, t)$ \\
\texttt{active\_fraction}               & Fraction of window with $\geq$1 active request \\
\texttt{sum\_max\_tokens}               & Total max-token budget of active requests \\
\texttt{sum\_output\_tokens\_completed} & Output tokens completed in $[t{-}1, t)$ \\
\texttt{max\_batch\_size}               & Peak concurrent batch size in the window \\
\texttt{dominant\_pattern\_enc}         & Encoded category of dominant arrival pattern \\
\texttt{has\_request\_info}             & Binary: any request metadata available \\
\bottomrule
\end{tabularx}
\end{table}

\begin{table}[!htbp]
\centering
\caption{NVML features polled at 1\,Hz.}
\label{tab:nvml_features}
\footnotesize
\setlength{\tabcolsep}{4pt}
\begin{tabularx}{\columnwidth}{@{}l>{\raggedright\arraybackslash}X@{}}
\toprule
\textbf{Feature} & \textbf{Description} \\
\midrule
\texttt{power\_draw\_w}            & Instantaneous power draw (W) \\
\texttt{gpu\_util\_pct}            & GPU compute utilisation (\%) \\
\texttt{mem\_util\_pct}            & Memory controller utilisation (\%) \\
\texttt{mem\_used\_mb}             & Memory in use (MB) \\
\texttt{mem\_total\_mb}            & Total device memory (MB) \\
\texttt{temp\_c}                   & GPU temperature (\textdegree C) \\
\texttt{pcie\_tx\_kb}              & PCIe transmit throughput (KB/s) \\
\texttt{pcie\_rx\_kb}              & PCIe receive throughput (KB/s) \\
\texttt{sm\_clock\_mhz}            & SM clock frequency (MHz) \\
\texttt{mem\_clock\_mhz}           & Memory clock frequency (MHz) \\
\texttt{power\_state}              & GPU power state (P-state) \\
\texttt{fan\_speed\_pct}           & Fan speed (\%) \\
\texttt{graphics\_clock\_mhz}      & Graphics clock frequency (MHz) \\
\texttt{video\_clock\_mhz}         & Video clock frequency (MHz) \\
\texttt{encoder\_util\_pct}        & Video encoder utilisation (\%) \\
\texttt{decoder\_util\_pct}        & Video decoder utilisation (\%) \\
\texttt{clocks\_throttle\_reasons} & Bitmask of active throttle reasons \\
\texttt{mem\_free\_mb}             & Free device memory (MB) \\
\bottomrule
\end{tabularx}
\end{table}

\subsection{RQ1 Supporting Figures}
\label{app:rq1}

\begin{figure}[H]
  \centering
  \includegraphics[width=0.9\columnwidth]{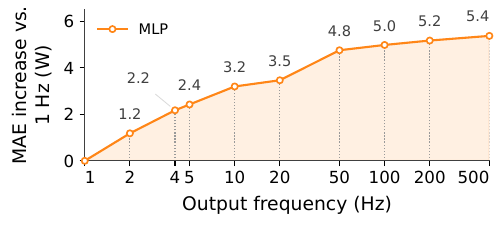}
  \caption{MAE vs.\ output frequency: steep below 20\,Hz, plateauing above 50\,Hz.}
  \label{fig:freq_performance_loss}
\end{figure}

\subsection{RQ3 Supporting Figures}
\label{app:rq3}

\begin{figure}[H]
  \centering
  \includegraphics[width=\columnwidth]{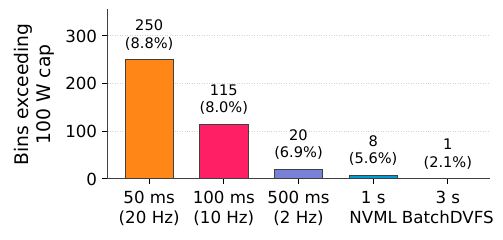}
\caption{Count and percentage of bins exceeding the 100\,W cap after re-binning the same trace at five temporal resolutions.}
  \label{fig:batchdvfs_resolution_visibility}
\end{figure}

\section{Additional Results}
\label{app:extra}

\subsection{Model Selection Ladder}

\begin{table}[H]
\centering
\caption{Full model-selection ladder underlying Figure~\ref{fig:model_selection}.}
\label{tab:model_selection}
\footnotesize
\setlength{\tabcolsep}{0pt}
\begin{tabular*}{\columnwidth}{@{\extracolsep{\fill}}lc}
\toprule
\textbf{Method} & \textbf{MAE (W)} $\downarrow$ \\
\midrule
ZOH (flat NVML)                       & 13.79 \\
Duty-cycle, activity at start         & 18.99 \\
Duty-cycle, activity at end           & 20.02 \\
Duty-cycle, oracle placement          & 15.75 \\
Ridge regression (27 features)        & 7.54 \\
Gradient-boosted trees (27 features)  & 4.02 $\pm$ 0.02 \\
MLP (27 features)                     & \textbf{4.05 $\pm$ 0.03} \\
\bottomrule
\end{tabular*}
\end{table}

\subsection{CUPTI Feature Ablation}

\begin{table}[H]
\centering
\caption{CUPTI feature ablation on the bursty-only subset. Req.\ = request-level features. The ZOH MAE of 8.04\,W is measured on the CUPTI ablation test set, while 13.79 W is measured on the main reconstruction test set.}
\label{tab:cupti_results}
\footnotesize
\setlength{\tabcolsep}{0pt}
\begin{tabular*}{\columnwidth}{@{\extracolsep{\fill}}lcccc}
\toprule
\textbf{Feature set} &
\textbf{\#Feat.} &
\shortstack[c]{\textbf{Test}\\\textbf{MAE}\\\textbf{(W)} $\downarrow$} &
\shortstack[c]{\textbf{OOD}\\\textbf{MAE}\\\textbf{(W)} $\downarrow$} &
\shortstack[c]{\textbf{Trans.}\\\textbf{$>$70\,W}\\\textbf{(\%)} $\uparrow$} \\
\midrule
NVML + Req.         & 27  & \textbf{2.93} & \textbf{5.60} & \textbf{69} \\
NVML + CUPTI + Req. & 627 & 3.89          & 7.33          & 58 \\
NVML + CUPTI            & 618 & 5.73          & 10.76         & 52 \\
ZOH (NVML)          & --  & 8.04          & 15.35         & -- \\
\bottomrule
\end{tabular*}
\end{table}

\subsection{Out-of-Distribution Evaluation}
\begin{table}[H]
\centering
\caption{Out-of-distribution evaluation.}
\label{tab:rq1_ood}
\footnotesize
\setlength{\tabcolsep}{0pt}
\begin{tabular*}{\columnwidth}{@{\extracolsep{\fill}}lc}
\toprule
\textbf{Dataset} & \textbf{MAE (W)} \\
\midrule
Test set (in-distribution)         & 4.05 $\pm$ 0.03 \\
ShareGPT (conversational)          & 5.45 \\
Mixed (concurrent requests)        & 6.47 \\
Raw NVML (ZOH baseline)            & 13.79 \\
\bottomrule
\end{tabular*}
\end{table}

\subsection{Per-Request Energy Error Breakdowns}
\label{app:energy-error}

\begin{table}[H]
\centering
\caption{Per-request energy error by duration.}
\label{tab:rq2_duration}
\footnotesize
\setlength{\tabcolsep}{0pt}
\begin{tabular*}{\columnwidth}{@{\extracolsep{\fill}}lrccc}
\toprule
\textbf{Duration} & \textbf{$n$} & \textbf{NVML (\%)} & \textbf{MLP (\%)} & \textbf{Improv.} \\
\midrule
$<$0.3\,s     & 401 & 18.31 & \textbf{2.07} & 88.7\% \\
0.5--1.0\,s   & 465 & 12.89 & \textbf{1.52} & 88.2\% \\
1--2\,s       & 188 & 13.15 & \textbf{1.09} & 91.7\% \\
$>$2\,s       & 133 & 9.01  & \textbf{0.70} & 92.3\% \\
\bottomrule
\end{tabular*}
\end{table}

\begin{table}[H]
\centering
\caption{Per-request energy error by workload pattern.}
\label{tab:rq2_pattern}
\footnotesize
\setlength{\tabcolsep}{0pt}
\begin{tabular*}{\columnwidth}{@{\extracolsep{\fill}}lrcc}
\toprule
\textbf{Pattern} & \textbf{$n$} & \textbf{NVML (\%)} & \textbf{MLP (\%)} \\
\midrule
batch           & 112 & 27.77 & \textbf{2.17} \\
rapid\_burst    & 801 & 12.48 & \textbf{1.34} \\
single\_long    & 110 & 7.51  & \textbf{0.57} \\
single\_short   & 164 & 18.74 & \textbf{2.77} \\
\bottomrule
\end{tabular*}
\end{table}

\subsection{Feature Lag Detail}

\begin{table}[H]
\centering
\caption{Feature lag analysis on 177 BatchDVFS timestamps.}
\label{tab:rq4_lag}
\footnotesize
\setlength{\tabcolsep}{0pt}
\begin{tabular*}{\columnwidth}{@{\extracolsep{\fill}}lcc}
\toprule
\textbf{Condition} & \textbf{MAE (W)} & \textbf{Bias (W)} \\
\midrule
MLP aligned       & 6.4  & $+0.8$ \\
MLP runtime       & 9.7  & $+1.9$ \\
Raw NVML          & 8.7  & $-3.5$ \\
MLP $+1$\,s lag   & 11.5 & $+0.0$ \\
MLP $+2$\,s lag   & 15.6 & $+0.6$ \\
MLP $+3$\,s lag   & 13.9 & $+0.3$ \\
\bottomrule
\end{tabular*}
\end{table}

\end{document}